\documentclass[aps,physrev,reprint,groupedaddress]{revtex4-2}

\usepackage[utf8]{inputenc}
\usepackage[T1]{fontenc}

\usepackage{hyperref}
\hypersetup{
	colorlinks=true,
	allcolors=blue   
}

\usepackage[percent]{overpic}

\newcommand{\fm}{\,\text{fm}^{-3} }

\newcommand{\mm}{\mathrm}

\def\apj{Astrophys. J.}  
 
\def\prc{Phys.~Rev.~C} 
\def\prd{Phys.~Rev.~D} 
\def\aap{Astron. Astrophys.}   
\def\mnras{Mon. Not. R. Astron. Soc.}             

\begin{document}

\title{Nuclear pasta in neutron stars: 3D quantum simulations at large scale}

\author{N.~N. Shchechilin}
\affiliation{Department of Physics, School of Science, Institute of Science Tokyo, Tokyo  152-8550, Japan}\email[]{shchechilin.n.aa@m.titech.ac.jp}

\affiliation{Institut d'Astronomie et d'Astrophysique,
Universit\'e Libre de Bruxelles - CP226, 1050 Brussels,  Belgium}

\author{W. Ryssens}
\affiliation{Institut d'Astronomie et d'Astrophysique,
Universit\'e Libre de Bruxelles - CP226, 1050 Brussels,  Belgium}

\author{N. Chamel}
\affiliation{Institut d'Astronomie et d'Astrophysique,
Universit\'e Libre de Bruxelles - CP226, 1050 Brussels,  Belgium}

\author{S. Goriely}
\affiliation{Institut d'Astronomie et d'Astrophysique,
Universit\'e Libre de Bruxelles - CP226, 1050 Brussels,  Belgium}

\date{\today}

\begin{abstract}

A vast nuclear pasta mantle residing beneath a neutron star's crust has long been predicted but remains unconfirmed, as its abundance and emergence depend heavily on the theoretical framework used. To address this, we perform fully self-consistent quantum-mechanical simulations on three-dimensional periodic grids. Our key advance is scale: we probe particle numbers and simulation volumes previously accessible only to classical molecular-dynamics approaches. We show that a reliable determination of the pasta hierarchy requires both quantum effects and sufficiently large volumes containing multiple repetitions of each structure. The resulting sequence is dominated by a hexagonal lattice of spatially modulated spaghetti and nearly planar lasagna configurations. We find that the pasta mantle replaces approximately 25\% of the crust by mass.

\end{abstract}

\maketitle

\section{Introduction}\label{sec:intro}

An exotic layer of nuclear pasta -- located between the crust and the core of neutron stars (NSs) -- was predicted over forty years ago~\cite{hashimotoShapeNucleiCrust1984,ravenhallStructureMatterNuclear1983}.
In the pasta region, nucleons assemble into extremely deformed clusters or spread apart, leaving only some
holes, all embedded in a charge-compensating background of free electrons. This topology of matter stands out from the
adjacent solid crust composed of spherical clusters. The symmetries of the majority of pasta structures
are typical of liquid crystals: the pasta \textit{mantle} is thus neither entirely solid nor liquid and its elastic properties reflect this~\cite{pethickLiquidCrystalsMantles1998}.
Anisotropy likewise impacts the transport coefficients~\cite{pelicer2023,yakovlevElectronTransportNuclear2015} with possible further modification by topological defects~\cite{horowitzDisorderedNuclearPasta2015}. Pasta phases can leave imprints in different observational properties of NSs, such as their magneto-thermal evolution~\cite{ponsHighlyResistiveLayer2013,jwc8-xfhv}, oscillation spectra~\cite{2026PhRvD.114b3009P}, and even their gravitational wave emission~\cite{2025ApJ...980..144L}. Yet, the existence of pasta is sensitive to modelling choices such that their presence and abundance in NS remain a matter of debate
\cite{douchinNuclearSurfaceCurvature2000,chamelTherePastaNeutron2022}.

The formation of peculiar topological structures is a ubiquitous phenomenon in frustrated systems. Block copolymers, for instance, exhibit a variety of shapes~\cite{Bates&Glenn_polymers99}. In nuclear matter, this is due to the competition between the nuclear surface energy and Coulomb repulsion, which fragments clusters and sets the periodicity length scales. An early study within the liquid drop model (LDM) led to the \textit{traditional} sequence of energetically favored predefined shapes with rising density: cylinders (spaghetti), slabs (lasagna), cylindrical holes (bucatini), and spherical holes (Swiss cheese)~\cite{oyamatsuFurtherStudyNuclear1984}. LDMs remain a popular framework and predict that half of the NS crust by mass can be replaced by pasta shapes~\cite{DinhThi+21a}, although particular models disfavor pasta~\cite{douchinUnifiedEquationState2001}.
Semiclassical (extended) Thomas-Fermi (ETF) calculations yield similar results: pasta phases emerge whenever the volume fraction of dense nuclear matter exceeds quasi-universal threshold values~\cite{shchechilinFillingFractionsFormation2025}.

Extensive classical molecular dynamics (CMD) calculations model the nucleons in pasta as classical particles that interact through a simplified nuclear potential~\cite{munozPhaseDiagramNuclear2024}: these methods can cover extreme computational domains and hundreds of thousands of particles to avoid shape biases~\cite{caplanAstromaterialScienceNuclear2017}. Simulating multiple replicas of a given pasta structure can also reveal topological defects in otherwise perfect crystal structures~\cite{horowitzDisorderedNuclearPasta2015,berryParkinggarageStructuresNuclear2016}. The classical picture is the main weakness: it comes as no surprise that CMD results tend to match those of semiclassical methods and typically result in a slightly diluted traditional pasta sequence with intermediate structures or defects~\cite{schneiderNuclearWaffles2014,caplanAstromaterialScienceNuclear2017}. CMD simulations are also rarely performed in cold $\beta$-equilibrated matter that constitutes NS because of crystallization effects.

Both LDM and CMD neglect one crucial aspect of dense matter: quantum shell effects. These
microscopic effects determine many features of the structure and reactions of atomic nuclei~\cite{Scamps&Simenel19,Nazarewicz18}, and accounting for them in nuclear-pasta simulations is essential. A suitable approach is to rely on nuclear density functional theory (NDFT)~\cite{Bender+2003}. Already, a simple perturbative treatment results in a dramatically reduced pasta layer, as proton shell corrections stabilize spherical clusters with magic proton numbers~\cite{pearsonUnifiedEquationsState2022,shchechilinUnifiedEquationsState2023} and reduce the binding of the spaghetti phase~\cite{shchechilinUnifiedEquationsState2024}. A consistent quantum approach to nuclear pasta is thus called for.

Computational requirements restricted previous nuclear-pasta simulations with energy density functionals (EDFs)
to narrow density ranges, fixed proton fractions, small simulation volumes and strictly periodic boundary conditions (PBC)~~\cite{magierskiStructureInnerCrust2002,gogeleinNuclearMatterCrust2007,fattoyevQuantumNuclearPasta2017,newtonGlassyQuantumNuclear2022}. 
The latter two limitations can strongly bias the final predicted structures. One way out is imposing either Bloch~\cite{chamelNeutronConductionInner2012,kashiwabaSelfconsistentBandCalculation2019,almiranteSuperfluidFractionRod2024a,yoshimuraSuperfluidBandTheory2026} or twist-averaged boundary conditions~\cite{schuetrumpfTwistaveragedBoundaryConditions2015}. However, both options raise the computational cost even further, limiting the surveys to small, primitive cells with a few predefined shapes. In this letter, we take an alternative road: we scale fully quantum three-dimensional PBC simulations to supercells encompassing several dozen pasta structures, in order to reliably establish pasta sequence.

\section{Setup}\label{sec:numset}

To inform the large-scale simulations, we first determine the optimal proton fraction and spacing between replicas for various pasta geometries based on ETF plus Strutinsky integral (ETFSI) calculations~\cite{shchechilinUnifiedEquationsState2024}. We then solve the Hartree-Fock  (HF) equations with Bardeen-Cooper-Schrieffer (BCS) pairing on a three-dimensional cubic real-space grid, imposing time-reversal, parity, $z$-signature and $y$-time-simplex
as self-consistent symmetries~\cite{boncheSolutionSkyrmeHF2005,ryssensSolutionSkyrmeHF+BCS2015}. We verified that a mesh spacing $dx \approx 1.2$ fm allows us to reach a numerical accuracy of $\lesssim0.1$ keV per nucleon~\cite{fattoyevQuantumNuclearPasta2017,newtonGlassyQuantumNuclear2022}. Our survey - up to 80~000 particles simultaneously - required more than 10 CPU.Mh and the multi-node computations to accommodate the large set of single-particle wavefunctions (spwfs). 
This feat was only possible thanks to the pre-exascale supercomputer LUMI and a new MPI parallelisation of our code MOCCa~\cite{Ryssens2026MOCCa} along the lines of~\cite{afibuzzamanScalableNuclearDensity2018}.
The same code was used to construct the BSkG4 parameter set of the generalized Skyrme EDF~\cite{gramsSkyrmeHartreeFock2025} that we employ here. The BSkG4 adjustment protocol incorporated the ground-state properties of thousands of finite nuclei, fission barriers, as well as state-of-the-art ab initio predictions for infinite nuclear matter, including pairing. It is thus perfectly suited for simulations of strongly deformed peculiar shapes immersed in a superfluid medium, as expected in the mantle of a NS. We consistently use BSkG4 spin-orbit coupling throughout this study.

Although we impose PBC, our computational domains accommodate several pasta replicas in each direction. This forces our spwfs to be periodic on a superlattice generated by the box vectors and corresponds to Born-von Karman boundary conditions with respect to the pasta lattice. Such a setting naturally reproduces the results with Bloch boundary conditions in the limit of large boxes. Another advantage of large computational domains is that they do not presume a perfect crystal structure and could reveal long-range order or topological defects.

To determine the
optimal configuration at each mean baryon number density $\bar{n}$, we scan the pool of pasta shapes that are frequently encountered in semiclassical calculations. For spheres and Swiss cheese, we consider three realistic crystalline structures: the simple cubic (sc), body-centered cubic (bcc) and face-centered cubic (fcc) lattice geometries. For spaghetti and bucatini, we account for square (sq) as well as hexagonal (hex)\footnote{Our numerical set-up enforces a hexagonal lattice that is slightly deformed; the energy we compute for this type of pasta is thus an upper bound.} structures. For lasagna, the initialization is trivial.
For each shape, we warm-start the calculations with the ETF(SI) mean-field potentials but then let the system evolve self-consistently. Some members of the triply periodic minimal surface family, such as the P surface~\cite{schuetrumpfSurveyNuclearPasta2019}, appear in our self-consistent simulations and are thus implicitly included in the survey.

\section{Results}\label{sec:res}

\subsection{Eliminating boundary effects through scale}\label{subsec:large_scales}

\begin{figure}
    \centering
    \includegraphics[width=\linewidth]{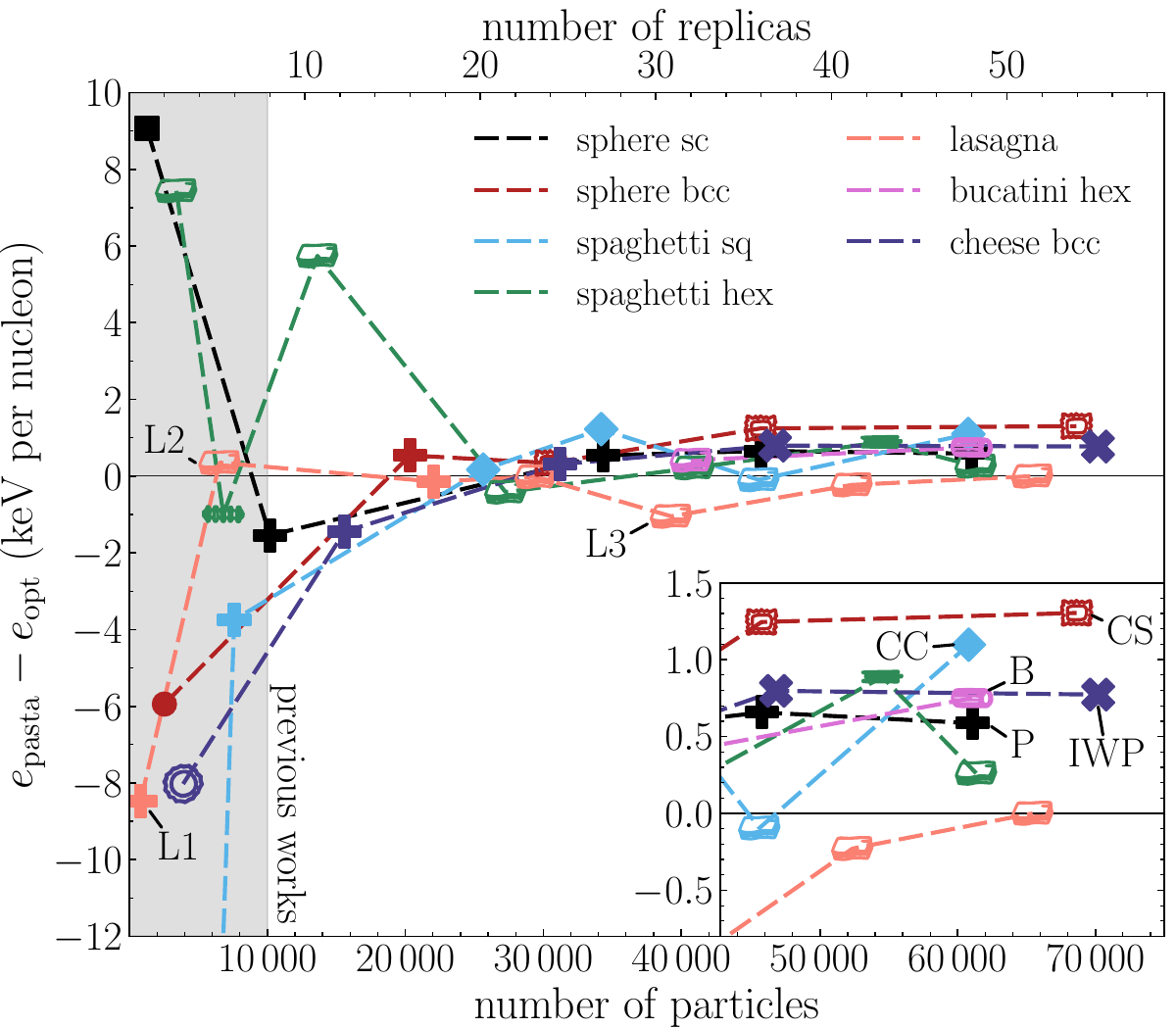}
    \caption{The energy per particle of pasta shapes, normalized to the optimal configuration, versus the number of particles in the computational domain. The mean baryon number density is fixed to $\bar{n}=0.074\fm$. The complementary horizontal axis displays the number of simple cubic primitive box realizations. 
    Line colors and symbols denote the initial and final shapes, respectively. The relevant shapes are annotated: L stands for lasagna, P for P surface, IWP for IWP surface, B for bucatini, CC for connected cylinders and CS for connected spheres. The gray zone indicates the regime of previous studies, and the insert zooms in on the vertical axis for our largest simulations.}
    \label{fig:e_vs_numpart}
\end{figure}

We begin with an illustrative run at $\bar{n}=0.074\fm$, where semiclassical calculations predict a lasagna phase as the ground state~\cite{shchechilinUnifiedEquationsState2024}.
Fig.~\ref{fig:e_vs_numpart} demonstrates the evolution of the energy per particle $e$ and the corresponding shape with the size of the computational domain (or the number of particles). For each calculation, we denote the shape used to initialize by colors and indicate the final self-consistent pasta structure by symbols.
For example, simulations initialized as a sc lattice systematically evolved to either a block-like shape (black square) in the case of a single primitive box or to a P surface (black bold crosses) for all larger calculations from two up to 48 replicas.

\begin{figure}
		\begin{overpic}[width=0.65\linewidth]{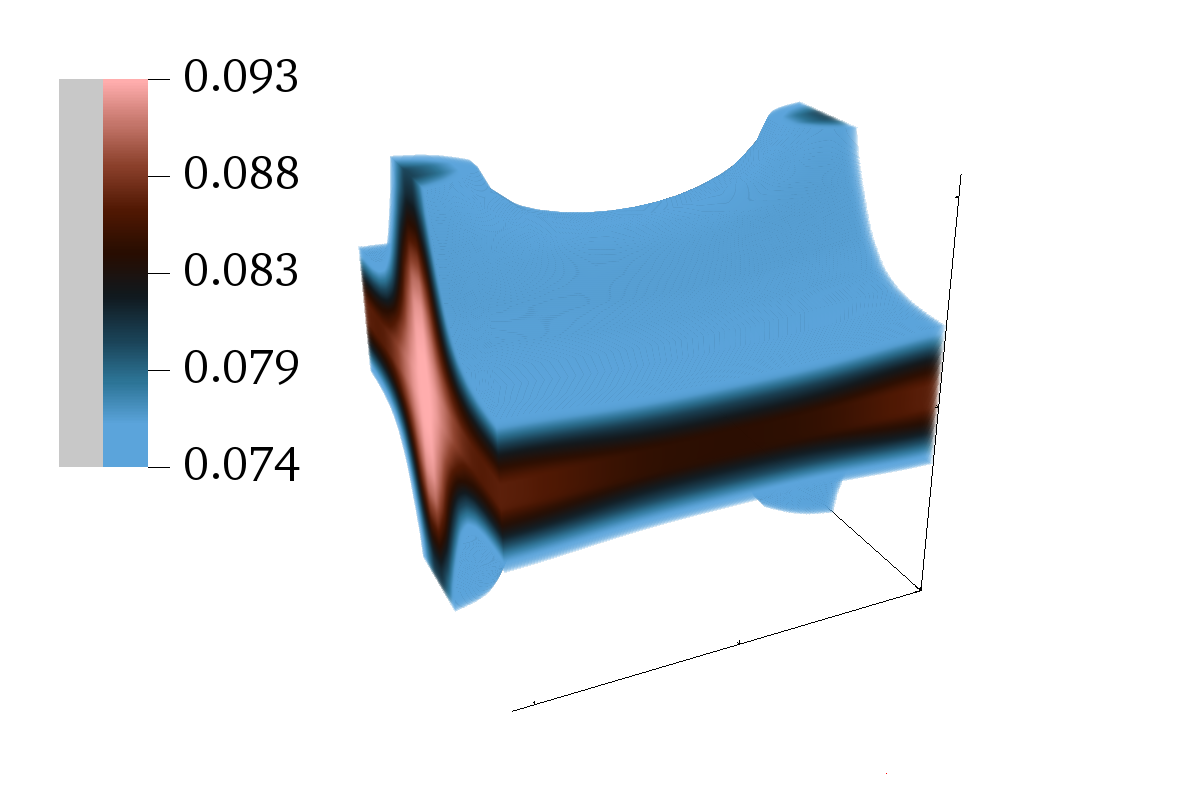}
			\put(67,3){\small $x$, fm}
			\put(88,38){\small $z$, fm}
			\put(62,7.5){\small 10}
			\put(45,2.5){\small 20}
			\put(82.4,48.5){\small 20}
			\put(80.5,30){\small 10}
			\put(5,64){\small $n_\mm{t}, \fm$}
			\put(55,64){{\fbox{L1: 1$\times$1$\times$1}}}
		\end{overpic}\vspace{0.6cm}
        		\begin{overpic}[width=0.65\linewidth]{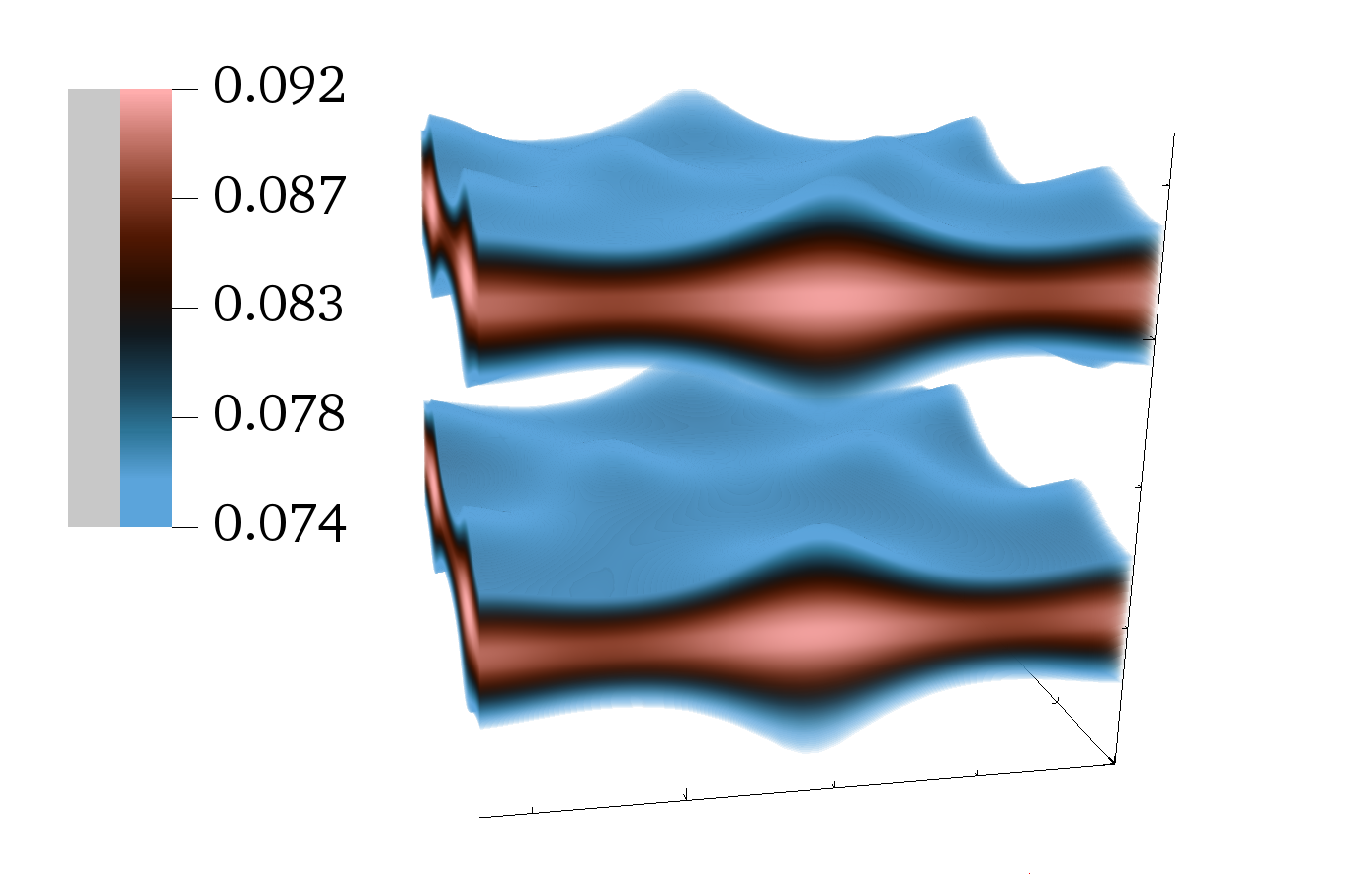}
			\put(57,-4){\small $x$, fm}
			\put(90,38){\small $z$, fm}
			\put(58.5,2.4){\small 20}
			\put(36,0.7){\small 40}
			\put(86,49){\small 40}
			\put(84,27.5){\small 20}
			\put(5,64){\small $n_\mm{t}, \fm$}
			\put(55,64){\fbox{L2: 2$\times$2$\times$2}}
		\end{overpic}\vspace{0.6cm}
		\begin{overpic}[width=0.65\linewidth]{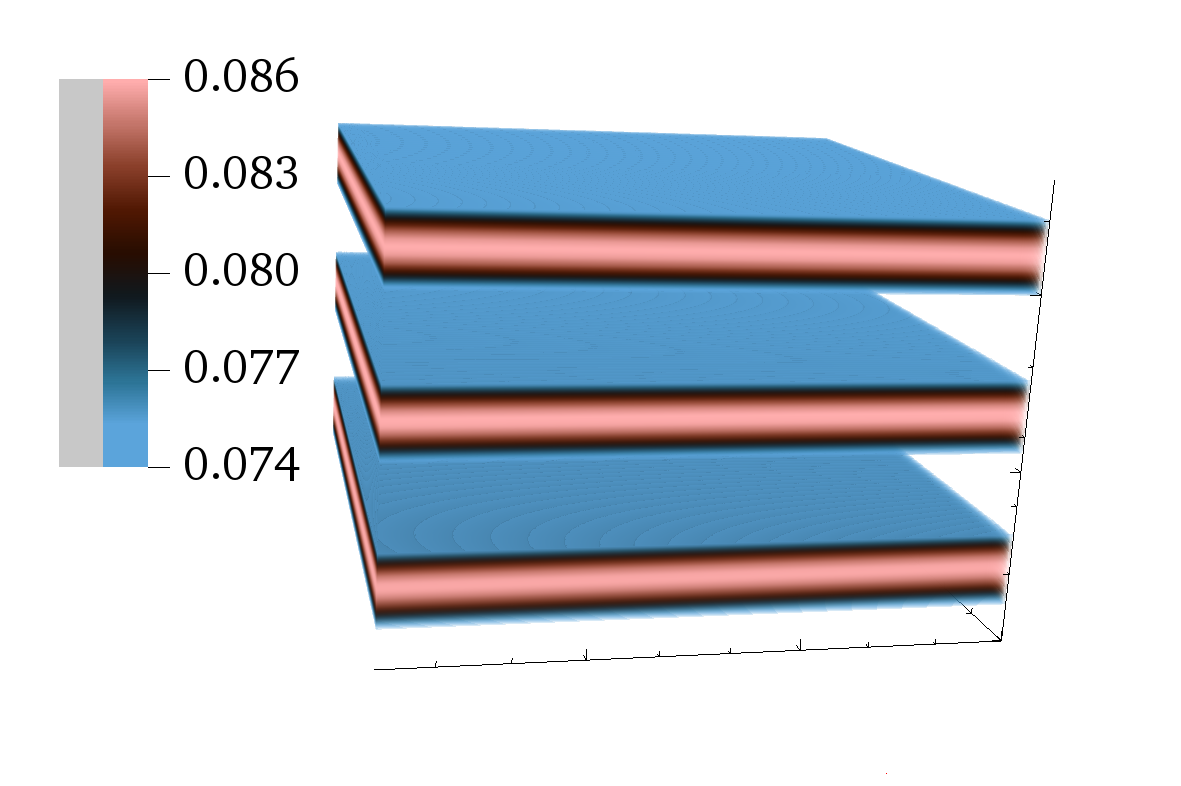}
			\put(55,1){\small $x$, fm}
			\put(94,36){\small $z$, fm}
			\put(89.7,46.5){\small 60}
			\put(88,28){\small 30}
			\put(66,6){\small 30}
			\put(47.5,5.6){\small 60}
			\put(5,63){\small $n_\mm{t}, \fm$}
			\put(55,62){\fbox{L3: 3$\times$4$\times$4}}
		\end{overpic}
        \caption{The evolution of shapes with the number of primitive cubic box replications. The annotations refer to Fig.~\ref{fig:e_vs_numpart}. Initial configurations consist of slabs. Color bars indicate the total number density $n_{\rm t}$. The iso-density surface corresponding to the mean number density $\bar{n}=0.074\fm$ clips the density background.}\label{fig:shape_evol}
\end{figure}

Lasagna provides another example of how the nucleons reorganize with increasing simulation volume.
Fig.~\ref{fig:shape_evol} features the stages of shape evolution, which are annotated as ``L1/2/3'' in Fig.~\ref{fig:e_vs_numpart}. We start with the smallest cubic box whose sides are equal to the spacing of the lasagna sheets. Despite imposing a plate-like guiding potential for the first 20 iterations, the PBC induces system reconfiguration to the crossed tubes. Doubling the number of elementary box realizations in each direction leaves more freedom to the spwfs and leads to wavy lasagna shapes.
Further increasing the number of replicas and considering a computational domain containing $A\sim$~40~000 particles produces flat lasagna. The same ideal lasagna slabs are observed in simulations with 52~352 and 65~440 particles; we conclude that this solution - which is the optimal one at $\bar{n}=0.074\fm$ - is converged w.r.t.~simulation volume. The pattern is universal over the different initialization shapes: when the simulation volume is too small, peculiar artificial geometries emerge that are absent in large domains. Only simulations with 30~000 particles or more yield reliable pasta structures that do not disappear in larger boxes.
On the other hand, simulations started from cylindrical potentials often find a way to rearrange into a lasagna structure even for extreme simulation volumes, which confirms the latter as the energy-optimal configuration at $\bar{n}=0.074$ fm$^{-3}$. While some calculations initialized as spaghetti end up trapped in a metastable state, such as a sq lattice of connected cylinders at $A\sim 60~000$. 

The key observation in Fig.~\ref{fig:e_vs_numpart} is the large error of $\gtrsim 10$\,keV per nucleon on the system's energy when simulating small boxes with PBC. Such simulations do not allow the reliable determination of the optimal pasta shape. Only by enlarging the computational domains to encompass three to five cluster replicas in each Cartesian direction -- i.e., considering more than 27 copies in total -- could the correct pasta hierarchy be extracted. As spwf orthonormalization, which dominates the computational cost, scales cubically, future NDFT pasta studies must thus scale up roughly 20~000 fold compared to past studies treating a single replica. The insert in Fig.~\ref{fig:e_vs_numpart} suggests that the excited states of lasagna are in the form of a P surface (labelled P), bucatini (B) and a Schoen I-graph-wrapped package (IWP). The two former phases have been identified in previous calculations~\cite{schuetrumpfTimedependentHartreeFockApproach2013,fattoyevQuantumNuclearPasta2017} but, to the best of our knowledge, we are the first to report the IWP minimal surface in the context of nuclear pasta.

\begin{figure*}
		\begin{overpic}[width=0.65\columnwidth]{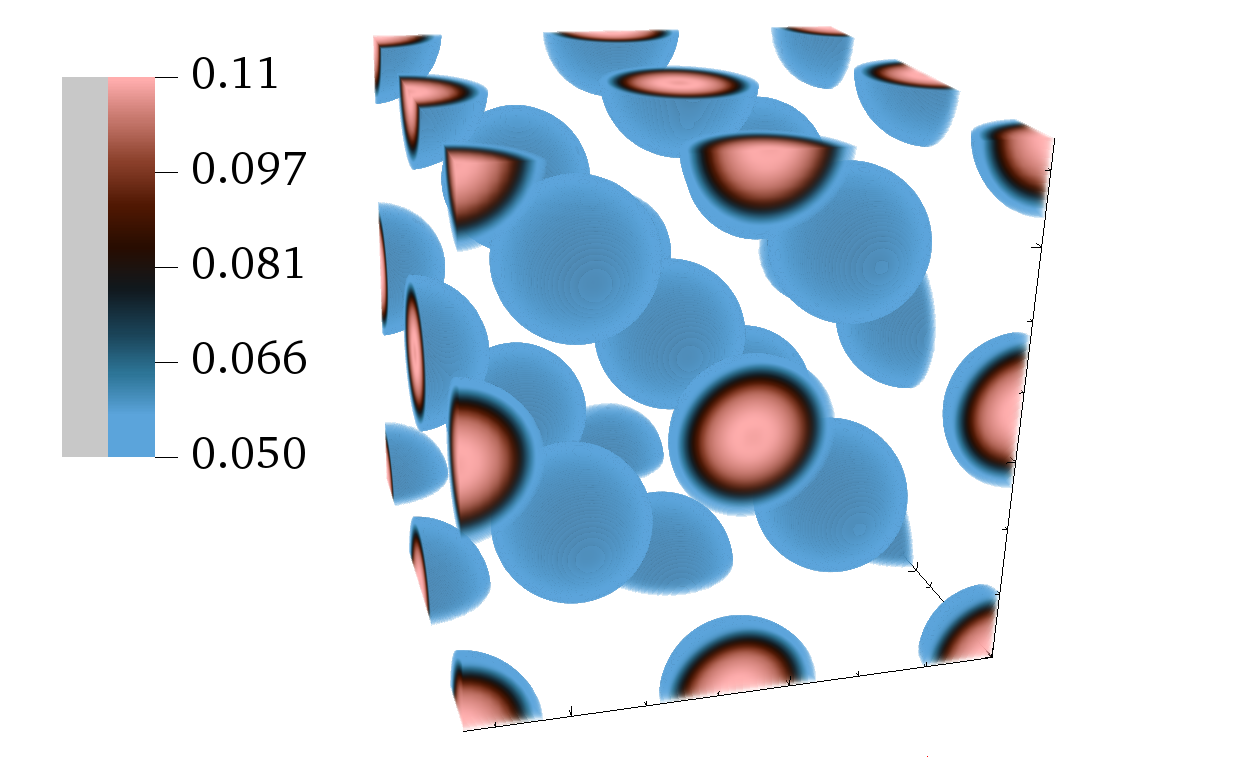}
			\put(57,-4){\small $x$, fm}
			\put(89,32){\small $z$, fm}
			\put(63,2.5){\small 30}
			\put(45.5,0){\small 60}
			\put(85.5,40.5){\small 60}
			\put(83,23){\small 30}
			\put(5,60){\small $n_\mm{t}, \fm$}
			\put(50,66){\fbox{\small $\bar{n}=0.05\fm$}}
		\end{overpic}
		\begin{overpic}[width=0.65\columnwidth]{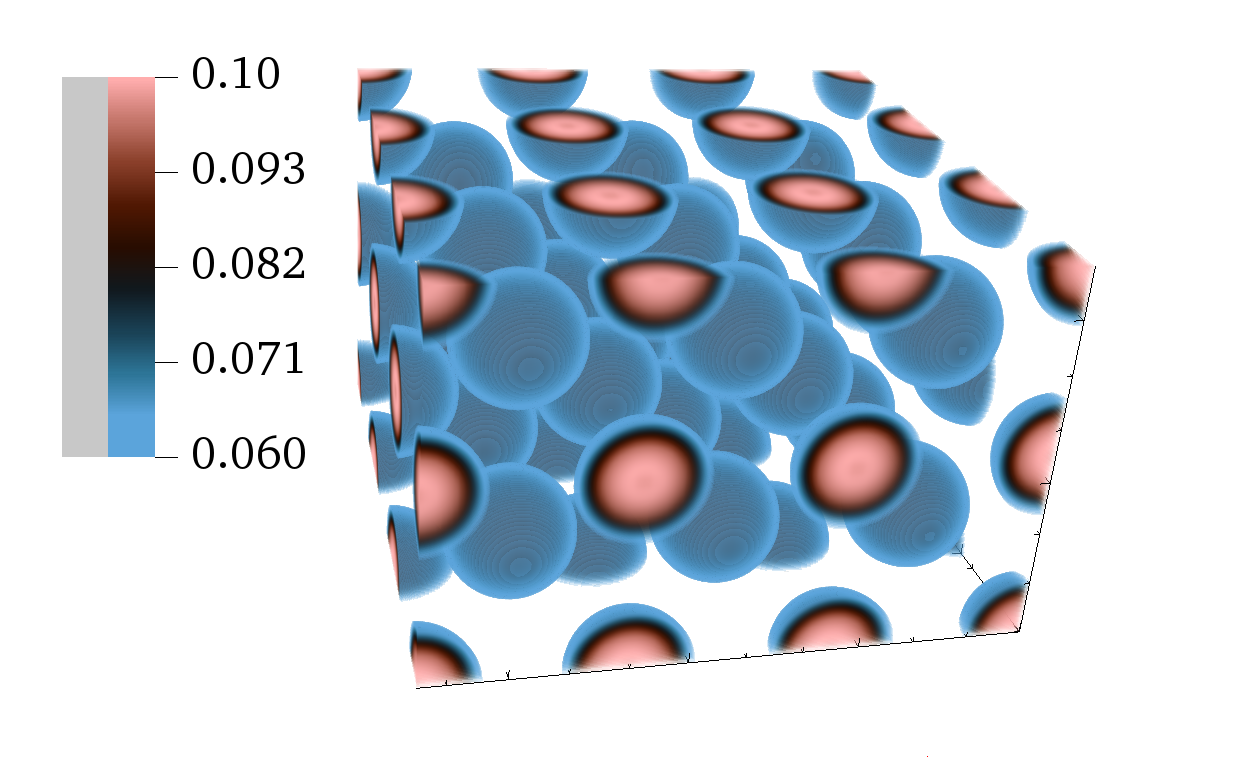}
			\put(53,-2){\small $x$, fm}
			\put(89,28){\small $z$, fm}
			\put(88.5,35){\small 60}
			\put(86,21.5){\small 30}
			\put(68,5){\small 30}
			\put(53.5,3.5){\small 60}
            \put(39,2.5){\small 90}
			\put(5,60){\small $n_\mm{t}, \fm$}
			\put(50,66){\fbox{\small $\bar{n}=0.06\fm$}}
		\end{overpic}
		\begin{overpic}[width=0.65\columnwidth]{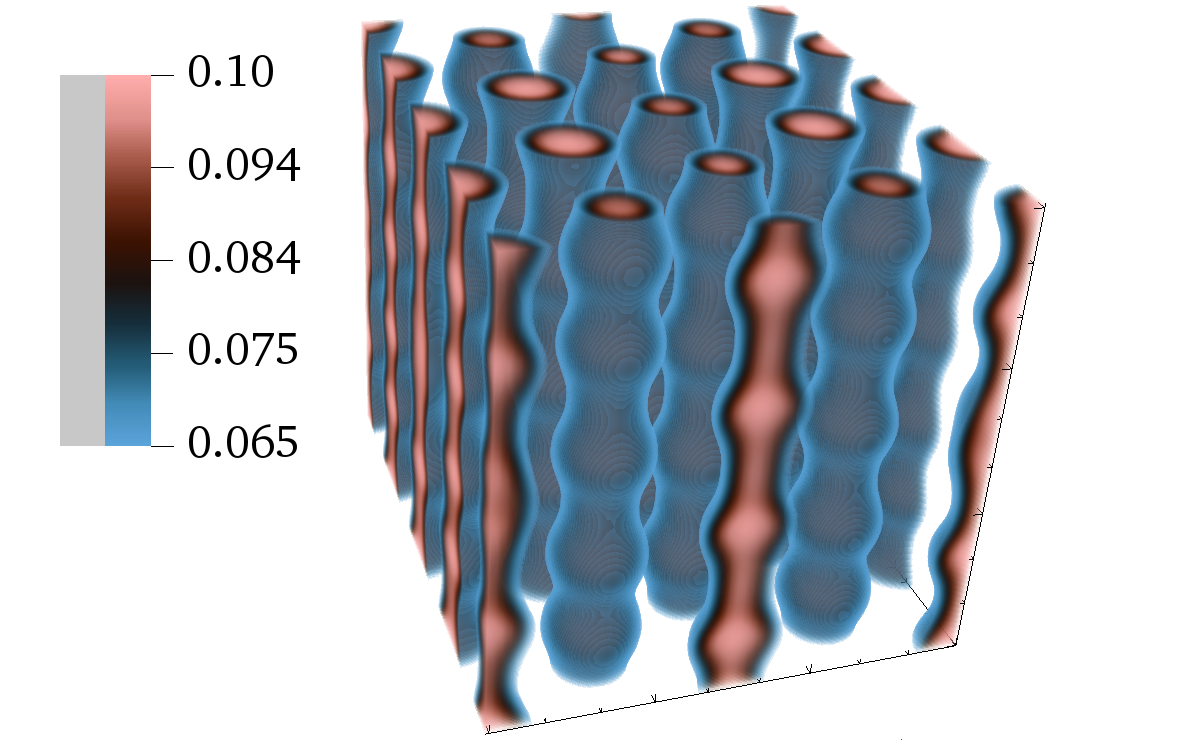}
			\put(64,-4){\small $x$, fm}
			\put(90,24){\small $z$, fm}
			\put(66,2){\small 30}
			\put(53.5,-0.5){\small 60}
            \put(39,-3){\small 90}
			\put(87.8,43.5){\small 90}
            \put(85.3,30){\small 60}
			\put(82.8,18){\small 30}
			\put(5,60){\small $n_\mm{t}, \fm$}
			\put(50,66){\fbox{\small $\bar{n}=0.065\fm$}}
		\end{overpic}\vspace{1cm}
        \begin{overpic}[width=0.65\columnwidth]{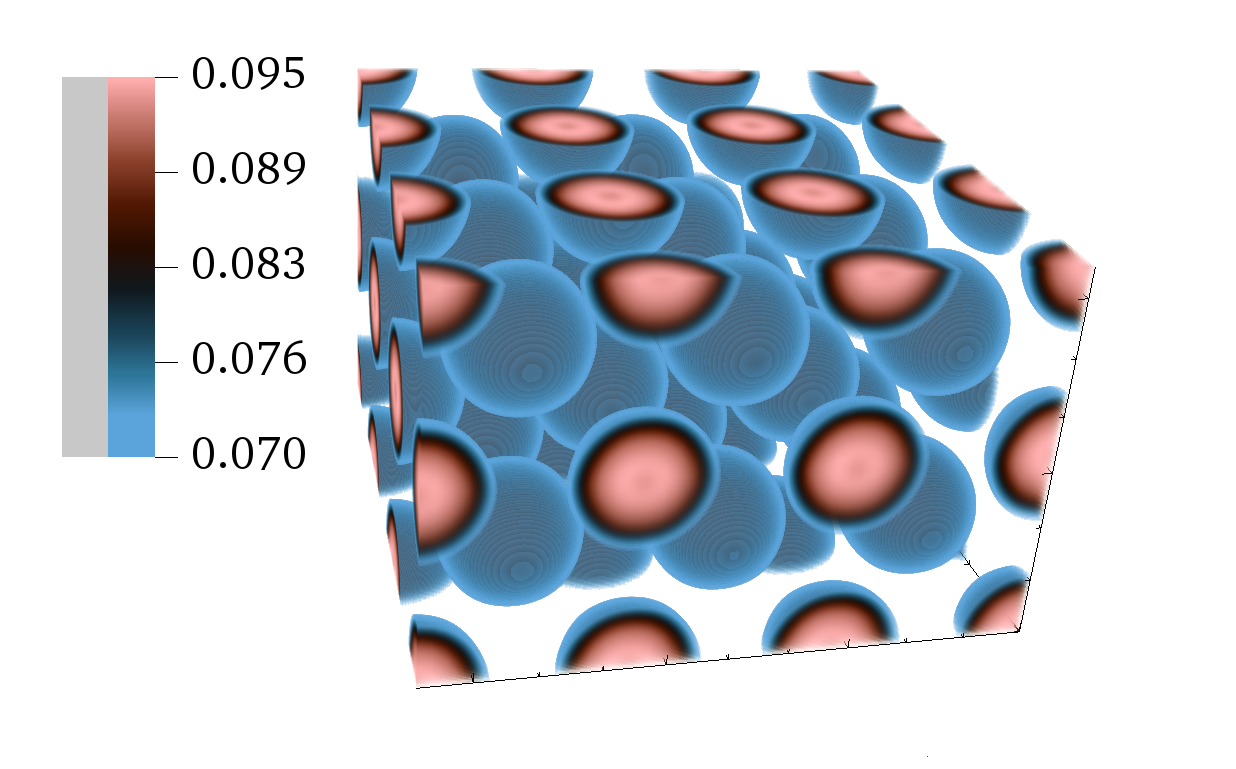}
		\put(55,-2){\small $x$, fm}
		\put(89,30){\small $z$, fm}
		\put(89,36.5){\small 60}
		\put(86,22){\small 30}
		\put(66.5,5){\small 30}
		\put(52,3.5){\small 60}
        \put(36.5,2){\small 90}
		\put(5,60){\small $n_\mm{t}, \fm$}
		\put(50,68){\fbox{\small $\bar{n}=0.07\fm$}}
	\end{overpic}
    \begin{overpic}[width=0.65\columnwidth]{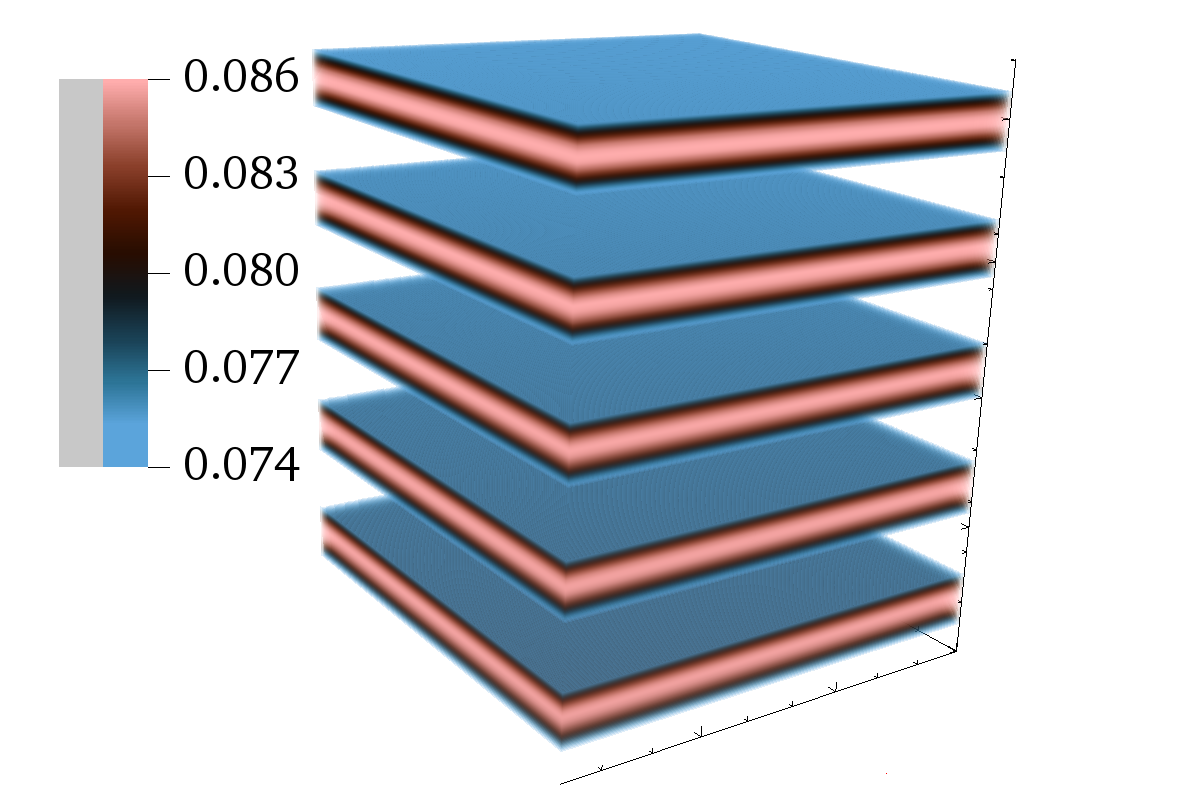}
			\put(72,-2){\small $x$, fm}
			\put(89,43){\small $z$, fm}
			\put(86,50){\small 90}
			\put(85,36){\small 60}
			\put(84,22){\small 30}
			\put(71,3.2){\small 30}
			\put(59.5,-0.5){\small 60}
			\put(5,63){\small $n_\mm{t}, \fm$}
			\put(50,68){\fbox{\small $\bar{n}=0.074\fm$}}
		\end{overpic}
\begin{overpic}[width=0.65\columnwidth]{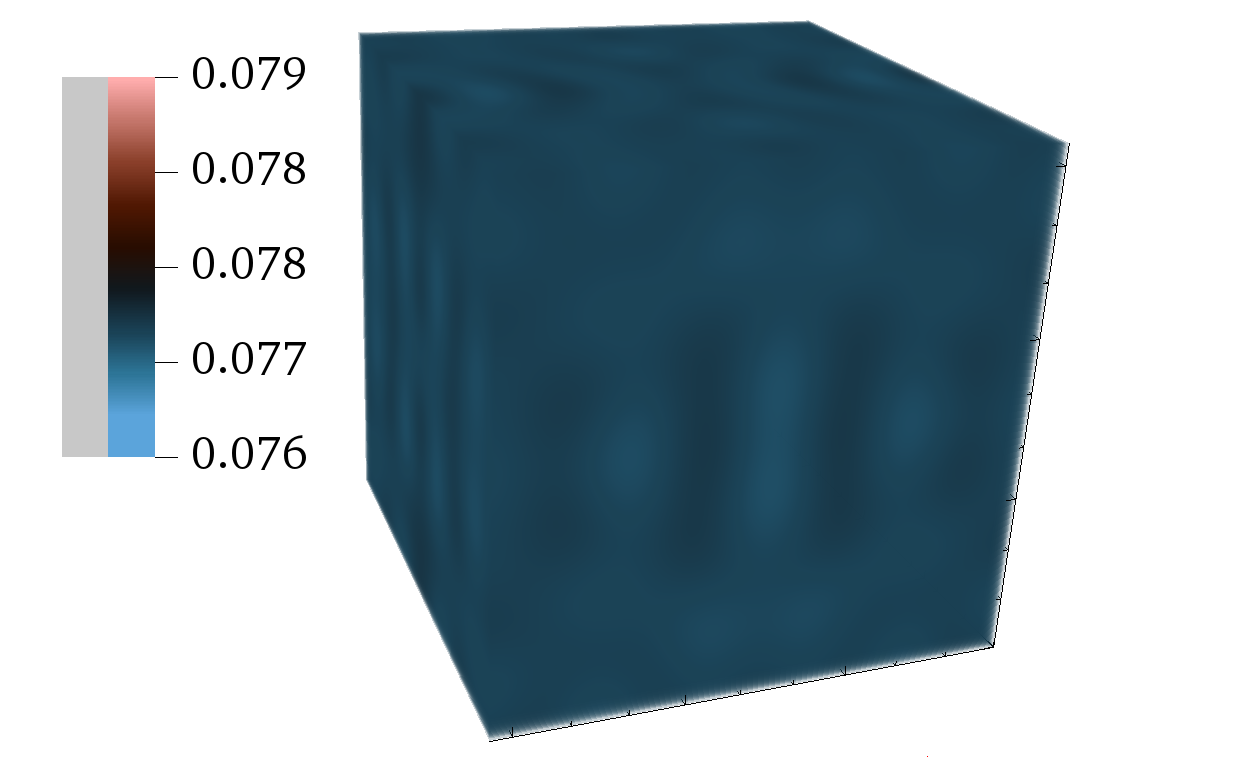}
			\put(64,-3.5){\small $x$, fm}
			\put(91,27){\small $z$, fm}
			\put(67.5,3){\small 30}
			\put(54.5,0.5){\small 60}
            \put(39.5,-2.5){\small 90}
            \put(87.5,47){\small 90}
			\put(85.5,33){\small 60}
			\put(83.5,20){\small 30}
			\put(50,68){\fbox{ $\bar{n}=0.077\fm$}}
			\put(5,60){\small $n_\mm{t}, \fm$}
		\end{overpic}
	\caption{Crust and mantle composition in the quantum NDFT simulations. 
    The frames above the pasta shapes indicate the mean baryon number density. The largest achieved computational domains are shown.
    The legend is the same as in  Fig.~\ref{fig:shape_evol}, except for the highest density, where the scale is adjusted to highlight the matter homogeneity.
    }\label{fig:pasta_sequence}
\end{figure*}   

\subsection{Pasta sequence}\label{subsec:sequence}

We extend the simulations to both lower and higher values of the mean baryon density to determine the mantle composition, which we present in Fig.~\ref{fig:pasta_sequence}. To eliminate finite-box-size effects and verify pasta stability, we enlarge the simulations until the energy differences no longer affect the conclusions; in doing so, we reach simulations with up to $80~000$ particles. As expected, we observe matter clustering into spheres in a bcc or fcc lattice at low densities. In fact, the energy difference between these configurations is about $10$~eV per particle, which is beyond the numerical accuracy we can attain at the moment. Our simulations thus indicate the domain below $\bar{n}\lesssim0.06\fm$ as the NS crust where spherical clusters reign, with a hex lattice of spaghetti being the second most optimal configuration.
Curiously, these spaghetti are not perfectly straight: they exhibit density modulations along the axial symmetry axis, in contrast to the majority of constrained semiclassical calculations (including ours~\cite{shchechilinUnifiedEquationsState2024}) as well as a 3D TF analysis~\cite{Okamoto+13}. However, various oscillations of spaghetti are visible in recent 3D ETF~\cite{nakamuraThreedimensionalOrbitalfreeDensity2026} and time-dependent Hartree-Fock-Bogoliubov~\cite{alba-arroyoLocalQuantumFriction2025} simulations. The emergent knots can appear in anti-phase with the others. Although the spaghetti phase is not the ground state, it does not tear apart to form spheres, which again illustrates the existence of several local minima in pasta phase space.

The spaghetti phase becomes the ground state at $\bar{n}=0.065\fm$, indicating the onset of nuclear pasta. The cylinders are still not perfect, and the density modulations persist even when we enlarge the simulation volume along the axial symmetry axis. For $A\gtrsim$~20~000, the distance between compression knots depends only slightly on the box size, being around $\sim 15-18$\,fm. Interestingly, spheres -- with 40 protons each as at low densities -- reappear and intersperse the pasta mantle at $\bar{n}=0.07\fm$ in a narrow region; spheres reentering was also discussed in ~\cite{magierskiStructureInnerCrust2002,shchechilinUnifiedEquationsState2024}. At $\bar{n}\approx0.071\fm$, spheres are replaced by the lasagna phase that dominates the composition at the bottom of the mantle. At $\bar{n}=0.077\fm$, we find homogeneous matter; a determination of the NS core in perfect agreement with our semiclassical estimates. We verified that the matter in the core remains stable at higher densities and does not clusterize, ensuring the thermodynamic consistency of our calculations.

We did not exhaustively scan all possible pasta phases, so we may have missed some geometries. On the other hand, the nucleons often reorganized when initialized with a traditional pasta shape and subsequently probed a wide variety of shapes. Some pasta phases not discussed above did appear in some of our smallest calculations but vanished in larger simulation volumes; an example is the waffle or network-like double P surface~\cite{caplanAstromaterialScienceNuclear2017,schuetrumpfSurveyNuclearPasta2019}. Meanwhile, P and IWP surfaces survive as metastable states even in large computational domains. Swiss cheese was unstable in all our runs with realistic box sizes. This shape might be confined to a narrow region of the mantle and challenging to find. Simulations without the ETFSI warmstart tended to get stuck in a highly excited local minimum. Such initialization produces gnocchi-like solutions at low density and either connected spaghetti or jungle-gym structures at higher values of $\bar{n}$.

\section{Conclusions}\label{sec:concl}

We have investigated the formation of exotic nuclear pasta structures below the critical density of cold-catalyzed NS matter with HF+BCS calculations on a three-dimensional grid subject to Born--von Karman PBC.
By extending our computational domains from primitive boxes to large supercells, we have obtained converged solutions that enable the reliable extraction of the energy-optimal pasta shapes. This is usually achieved for $A\gtrsim 40~000$ particles. 

In this way, we have determined the pasta sequence, predicted by the BSkG4 EDF parametrization. The transition from spheres to a hexagonal lattice of spaghetti occurs
around $\bar{n}=0.065\fm$.  Interestingly, the spaghetti acquire density modulations along their axis of symmetry. At higher densities, the spaghetti again alternate with spheres arranged in a bcc or fcc lattice. 
However, spheres reappear only within a narrow density interval. The remaining high-density domain, above $\bar{n}=0.071\fm$, is filled with lasagna that mostly retains the ideal slab structure. At $\bar{n}_\mathrm{c}=0.077\fm$, the NS core is reached, where the homogeneous matter was verified to be stable against small perturbations.

We have confirmed that frustrated matter in the mantle possesses multiple closely spaced energy minima. In particular, bucatini, P and IWP shapes emerge as metastable states. Various percolated morphologies lying in the local minima have also been observed in the runs without guiding potentials, but with induced density fluctuations in homogeneous matter. This suggests that, at finite temperatures, the mantle could crystallize into various domains.  

We estimate that the mantle spans around $5\%$ of the region where nuclear matter clusters by thickness and comprises roughly $25\%$ of the crust by mass. These values are substantially lower than our ETF predictions of $10\%$ and $40\%$, and starkly contrast with the ETFSI results of $1\%$ and $6\%$, respectively. We expect the presence of pasta phases in NS to be a robust conclusion, even if some uncertainties remain. For instance, treating pairing at the Bogoliubov level is unlikely to wash out pasta structures as the accuracy of the BCS approximation increases when approaching homogeneous matter~\cite{chamelFurtherExplorationsSkyrmeHartreeFockBogoliubov2008}.
Somewhat different results could be obtained with other functional parameterizations, particularly if these models differ in their symmetry energy. However, BSkG4 has a value of the slope of the symmetry energy -- $L = 55.67$ MeV -- that is close to the upper limit inferred from experiments, and models with lower $L$ could lead to even more pasta~\cite{shchechilinUnifiedEquationsState2023}.

It is now time to target quantities directly linked to NS observations with this microscopic, quantum-mechanical and artifact-free way to study pasta phases. For instance, the mechanical and transport properties of the mantle are predicted to affect the size of `mountains'
driving the emission of gravitational waves, or cause the rapid decay of their magnetic field~\cite{ponsHighlyResistiveLayer2013}. The pasta configurations available in~\cite{Shchechilin2026data} can also serve to warmstart dynamic codes to study vibrations of pasta phases and their response to superfluid flow~\cite{pecakTimedependentNuclearEnergydensity2024a,2024PhRvC.110f5802A,yoshimuraSuperfluidBandTheory2026}, a mechanism through which pasta might impact pulsar glitches that are thought to be caused by the motion of quantized vortices in the mantle-crust region~\cite{antonelliInsightsPhysicsNeutron2022}.

\begin{acknowledgments}
We are grateful to Michael Urban, Andrey Chugunov and Daniel P\c{e}cak for fruitful discussions.
We acknowledge EuroCC Belgium for awarding us access to the LUMI supercomputer, infrastructure owned by the EuroHPC Joint Undertaking and hosted by the CSC (Finland) and the LUMI consortium. We acknowledge further computational resources made available on the Tier-1 supercomputer Lucia of the Fédération Wallonie-Bruxelles, infrastructure funded by the Walloon Region under the grant agreement nr. 1117545 and provided by the Consortium des Équipements de Calcul
Intensif (CÉCI), funded by the Fonds de la Recherche Scientifique de Belgique (F.R.S.-FNRS) under Grant No. 2.5020.11 and by the Walloon Region. The work was financially supported by the FWO (Belgium) and the Fonds de la Recherche Scientifique (F.R.S.-FNRS) (Belgium) under the Excellence of Science (EOS) programme (project No. 40007501) and by JSPS KAKENHI Grant No. JP25H01269. This work also received funding from the F.R.S.-FNRS under Grant No. IISN 4.4502.19 and under the MIS Project nr. 4002844. W.R., N.S. and S.G. are Research Associates of the F.R.S.-FNRS.

\end{acknowledgments}

\section*{Data Availability}
The data files containing nucleon density distributions can be found in \cite{Shchechilin2026data}. More materials can be provided upon reasonable request.

\bibliography{references,references2}

\begin{thebibliography}{52}%
\makeatletter
\providecommand \@ifxundefined [1]{%
 \@ifx{#1\undefined}
}%
\providecommand \@ifnum [1]{%
 \ifnum #1\expandafter \@firstoftwo
 \else \expandafter \@secondoftwo
 \fi
}%
\providecommand \@ifx [1]{%
 \ifx #1\expandafter \@firstoftwo
 \else \expandafter \@secondoftwo
 \fi
}%
\providecommand \natexlab [1]{#1}%
\providecommand \enquote  [1]{``#1''}%
\providecommand \bibnamefont  [1]{#1}%
\providecommand \bibfnamefont [1]{#1}%
\providecommand \citenamefont [1]{#1}%
\providecommand \href@noop [0]{\@secondoftwo}%
\providecommand \href [0]{\begingroup \@sanitize@url \@href}%
\providecommand \@href[1]{\@@startlink{#1}\@@href}%
\providecommand \@@href[1]{\endgroup#1\@@endlink}%
\providecommand \@sanitize@url [0]{\catcode `\\12\catcode `\$12\catcode
  `\&12\catcode `\#12\catcode `\^12\catcode `\_12\catcode `\%12\relax}%
\providecommand \@@startlink[1]{}%
\providecommand \@@endlink[0]{}%
\providecommand \url  [0]{\begingroup\@sanitize@url \@url }%
\providecommand \@url [1]{\endgroup\@href {#1}{\urlprefix }}%
\providecommand \urlprefix  [0]{URL }%
\providecommand \Eprint [0]{\href }%
\providecommand \doibase [0]{https://doi.org/}%
\providecommand \selectlanguage [0]{\@gobble}%
\providecommand \bibinfo  [0]{\@secondoftwo}%
\providecommand \bibfield  [0]{\@secondoftwo}%
\providecommand \translation [1]{[#1]}%
\providecommand \BibitemOpen [0]{}%
\providecommand \bibitemStop [0]{}%
\providecommand \bibitemNoStop [0]{.\EOS\space}%
\providecommand \EOS [0]{\spacefactor3000\relax}%
\providecommand \BibitemShut  [1]{\csname bibitem#1\endcsname}%
\let\auto@bib@innerbib\@empty
\bibitem [{\citenamefont {Hashimoto}\ \emph {et~al.}(1984)\citenamefont
  {Hashimoto}, \citenamefont {Seki},\ and\ \citenamefont
  {Yamada}}]{hashimotoShapeNucleiCrust1984}%
  \BibitemOpen
  \bibfield  {author} {\bibinfo {author} {\bibfnamefont {M.-a.}\ \bibnamefont
  {Hashimoto}}, \bibinfo {author} {\bibfnamefont {H.}~\bibnamefont {Seki}},\
  and\ \bibinfo {author} {\bibfnamefont {M.}~\bibnamefont {Yamada}},\
  }\bibfield  {title} {\bibinfo {title} {Shape of {{Nuclei}} in the {{Crust}}
  of {{Neutron Star}}},\ }\href {https://doi.org/10.1143/PTP.71.320} {\bibfield
   {journal} {\bibinfo  {journal} {Progress of Theoretical Physics}\ }\textbf
  {\bibinfo {volume} {71}},\ \bibinfo {pages} {320} (\bibinfo {year}
  {1984})}\BibitemShut {NoStop}%
\bibitem [{\citenamefont {Ravenhall}\ \emph {et~al.}(1983)\citenamefont
  {Ravenhall}, \citenamefont {Pethick},\ and\ \citenamefont
  {Wilson}}]{ravenhallStructureMatterNuclear1983}%
  \BibitemOpen
  \bibfield  {author} {\bibinfo {author} {\bibfnamefont {D.~G.}\ \bibnamefont
  {Ravenhall}}, \bibinfo {author} {\bibfnamefont {C.~J.}\ \bibnamefont
  {Pethick}},\ and\ \bibinfo {author} {\bibfnamefont {J.~R.}\ \bibnamefont
  {Wilson}},\ }\bibfield  {title} {\bibinfo {title} {Structure of {{Matter}}
  below {{Nuclear Saturation Density}}},\ }\href
  {https://doi.org/10.1103/PhysRevLett.50.2066} {\bibfield  {journal} {\bibinfo
   {journal} {Physical Review Letters}\ }\textbf {\bibinfo {volume} {50}},\
  \bibinfo {pages} {2066} (\bibinfo {year} {1983})}\BibitemShut {NoStop}%
\bibitem [{\citenamefont {Pethick}\ and\ \citenamefont
  {Potekhin}(1998)}]{pethickLiquidCrystalsMantles1998}%
  \BibitemOpen
  \bibfield  {author} {\bibinfo {author} {\bibfnamefont {C.~J.}\ \bibnamefont
  {Pethick}}\ and\ \bibinfo {author} {\bibfnamefont {A.~Y.}\ \bibnamefont
  {Potekhin}},\ }\bibfield  {title} {\bibinfo {title} {Liquid crystals in the
  mantles of neutron stars},\ }\href
  {https://doi.org/10.1016/S0370-2693(98)00341-4} {\bibfield  {journal}
  {\bibinfo  {journal} {Physics Letters B}\ }\textbf {\bibinfo {volume}
  {427}},\ \bibinfo {pages} {7} (\bibinfo {year} {1998})},\ \Eprint
  {https://arxiv.org/abs/astro-ph/9803154} {arXiv:astro-ph/9803154}
  \BibitemShut {NoStop}%
\bibitem [{\citenamefont {{Pelicer}}\ \emph {et~al.}(2023)\citenamefont
  {{Pelicer}}, \citenamefont {{Antonelli}}, \citenamefont {{Menezes}},\ and\
  \citenamefont {{Gulminelli}}}]{pelicer2023}%
  \BibitemOpen
  \bibfield  {author} {\bibinfo {author} {\bibfnamefont {M.~R.}\ \bibnamefont
  {{Pelicer}}}, \bibinfo {author} {\bibfnamefont {M.}~\bibnamefont
  {{Antonelli}}}, \bibinfo {author} {\bibfnamefont {D.~P.}\ \bibnamefont
  {{Menezes}}},\ and\ \bibinfo {author} {\bibfnamefont {F.}~\bibnamefont
  {{Gulminelli}}},\ }\bibfield  {title} {\bibinfo {title} {{Anisotropic
  electron transport in the nuclear pasta phase}},\ }\href
  {https://doi.org/10.1093/mnras/stad562} {\bibfield  {journal} {\bibinfo
  {journal} {\mnras}\ }\textbf {\bibinfo {volume} {521}},\ \bibinfo {pages}
  {743} (\bibinfo {year} {2023})}\BibitemShut {NoStop}%
\bibitem [{\citenamefont
  {Yakovlev}(2015)}]{yakovlevElectronTransportNuclear2015}%
  \BibitemOpen
  \bibfield  {author} {\bibinfo {author} {\bibfnamefont {D.~G.}\ \bibnamefont
  {Yakovlev}},\ }\bibfield  {title} {\bibinfo {title} {Electron transport
  through nuclear pasta in magnetized neutron stars},\ }\href
  {https://doi.org/10.1093/mnras/stv1642} {\bibfield  {journal} {\bibinfo
  {journal} {Monthly Notices of the Royal Astronomical Society}\ }\textbf
  {\bibinfo {volume} {453}},\ \bibinfo {pages} {581} (\bibinfo {year}
  {2015})},\ \Eprint {https://arxiv.org/abs/1508.02603} {arXiv:1508.02603
  [astro-ph, physics:nucl-th]} \BibitemShut {NoStop}%
\bibitem [{\citenamefont {Horowitz}\ \emph {et~al.}(2015)\citenamefont
  {Horowitz}, \citenamefont {Berry}, \citenamefont {Briggs}, \citenamefont
  {Caplan}, \citenamefont {Cumming},\ and\ \citenamefont
  {Schneider}}]{horowitzDisorderedNuclearPasta2015}%
  \BibitemOpen
  \bibfield  {author} {\bibinfo {author} {\bibfnamefont {C.~J.}\ \bibnamefont
  {Horowitz}}, \bibinfo {author} {\bibfnamefont {D.~K.}\ \bibnamefont {Berry}},
  \bibinfo {author} {\bibfnamefont {C.~M.}\ \bibnamefont {Briggs}}, \bibinfo
  {author} {\bibfnamefont {M.~E.}\ \bibnamefont {Caplan}}, \bibinfo {author}
  {\bibfnamefont {A.}~\bibnamefont {Cumming}},\ and\ \bibinfo {author}
  {\bibfnamefont {A.~S.}\ \bibnamefont {Schneider}},\ }\bibfield  {title}
  {\bibinfo {title} {Disordered {{Nuclear Pasta}}, {{Magnetic Field Decay}},
  and {{Crust Cooling}} in {{Neutron Stars}}},\ }\href
  {https://doi.org/10.1103/PhysRevLett.114.031102} {\bibfield  {journal}
  {\bibinfo  {journal} {Physical Review Letters}\ }\textbf {\bibinfo {volume}
  {114}},\ \bibinfo {pages} {031102} (\bibinfo {year} {2015})}\BibitemShut
  {NoStop}%
\bibitem [{\citenamefont {Pons}\ \emph {et~al.}(2013)\citenamefont {Pons},
  \citenamefont {Vigan{\`o}},\ and\ \citenamefont
  {Rea}}]{ponsHighlyResistiveLayer2013}%
  \BibitemOpen
  \bibfield  {author} {\bibinfo {author} {\bibfnamefont {J.~A.}\ \bibnamefont
  {Pons}}, \bibinfo {author} {\bibfnamefont {D.}~\bibnamefont {Vigan{\`o}}},\
  and\ \bibinfo {author} {\bibfnamefont {N.}~\bibnamefont {Rea}},\ }\bibfield
  {title} {\bibinfo {title} {A highly resistive layer within the crust of
  {{X-ray}} pulsars limits their spin periods},\ }\href
  {https://doi.org/10.1038/nphys2640} {\bibfield  {journal} {\bibinfo
  {journal} {Nature Physics}\ }\textbf {\bibinfo {volume} {9}},\ \bibinfo
  {pages} {431} (\bibinfo {year} {2013})}\BibitemShut {NoStop}%
\bibitem [{\citenamefont {Jain}\ \emph {et~al.}(2025)\citenamefont {Jain},
  \citenamefont {Brown}, \citenamefont {Schatz}, \citenamefont {Afanasjev},
  \citenamefont {Beard}, \citenamefont {Gasques}, \citenamefont {Grace},
  \citenamefont {Heger}, \citenamefont {Hitt}, \citenamefont {Hix},
  \citenamefont {Lau}, \citenamefont {Ong}, \citenamefont {Wiescher},\ and\
  \citenamefont {Xu}}]{jwc8-xfhv}%
  \BibitemOpen
  \bibfield  {author} {\bibinfo {author} {\bibfnamefont {R.}~\bibnamefont
  {Jain}}, \bibinfo {author} {\bibfnamefont {E.~F.}\ \bibnamefont {Brown}},
  \bibinfo {author} {\bibfnamefont {H.}~\bibnamefont {Schatz}}, \bibinfo
  {author} {\bibfnamefont {A.~V.}\ \bibnamefont {Afanasjev}}, \bibinfo {author}
  {\bibfnamefont {M.}~\bibnamefont {Beard}}, \bibinfo {author} {\bibfnamefont
  {L.~R.}\ \bibnamefont {Gasques}}, \bibinfo {author} {\bibfnamefont
  {J.}~\bibnamefont {Grace}}, \bibinfo {author} {\bibfnamefont
  {A.}~\bibnamefont {Heger}}, \bibinfo {author} {\bibfnamefont {G.~W.}\
  \bibnamefont {Hitt}}, \bibinfo {author} {\bibfnamefont {W.~R.}\ \bibnamefont
  {Hix}}, \bibinfo {author} {\bibfnamefont {R.}~\bibnamefont {Lau}}, \bibinfo
  {author} {\bibfnamefont {W.-J.}\ \bibnamefont {Ong}}, \bibinfo {author}
  {\bibfnamefont {M.}~\bibnamefont {Wiescher}},\ and\ \bibinfo {author}
  {\bibfnamefont {Y.}~\bibnamefont {Xu}},\ }\bibfield  {title} {\bibinfo
  {title} {Crust composition and the shallow heat source in ks 1731--260},\
  }\href {https://doi.org/10.1103/jwc8-xfhv} {\bibfield  {journal} {\bibinfo
  {journal} {Phys. Rev. Lett.}\ }\textbf {\bibinfo {volume} {135}},\ \bibinfo
  {pages} {162701} (\bibinfo {year} {2025})}\BibitemShut {NoStop}%
\bibitem [{\citenamefont {{Parmar}}\ and\ \citenamefont
  {{Bombaci}}(2026)}]{2026PhRvD.114b3009P}%
  \BibitemOpen
  \bibfield  {author} {\bibinfo {author} {\bibfnamefont {V.}~\bibnamefont
  {{Parmar}}}\ and\ \bibinfo {author} {\bibfnamefont {I.}~\bibnamefont
  {{Bombaci}}},\ }\bibfield  {title} {\bibinfo {title} {{Nuclear pasta and
  crustal quasiperiodic oscillations in neutron stars}},\ }\href
  {https://doi.org/10.1103/qyqv-ldbd} {\bibfield  {journal} {\bibinfo
  {journal} {\prd}\ }\textbf {\bibinfo {volume} {114}},\ \bibinfo {eid}
  {023009} (\bibinfo {year} {2026})}\BibitemShut {NoStop}%
\bibitem [{\citenamefont {{Li}}\ \emph {et~al.}(2025)\citenamefont {{Li}},
  \citenamefont {{Shao}}, \citenamefont {{Xia}},\ and\ \citenamefont
  {{Xu}}}]{2025ApJ...980..144L}%
  \BibitemOpen
  \bibfield  {author} {\bibinfo {author} {\bibfnamefont {H.-B.}\ \bibnamefont
  {{Li}}}, \bibinfo {author} {\bibfnamefont {L.}~\bibnamefont {{Shao}}},
  \bibinfo {author} {\bibfnamefont {C.-J.}\ \bibnamefont {{Xia}}},\ and\
  \bibinfo {author} {\bibfnamefont {R.-X.}\ \bibnamefont {{Xu}}},\ }\bibfield
  {title} {\bibinfo {title} {{Continuous Gravitational Waves from Thermal
  Mountains on Accreting Neutron Stars: Effect of the Nuclear Pasta Phase}},\
  }\href {https://doi.org/10.3847/1538-4357/adadf2} {\bibfield  {journal}
  {\bibinfo  {journal} {\apj}\ }\textbf {\bibinfo {volume} {980}},\ \bibinfo
  {eid} {144} (\bibinfo {year} {2025})}\BibitemShut {NoStop}%
\bibitem [{\citenamefont {Douchin}\ \emph {et~al.}(2000)\citenamefont
  {Douchin}, \citenamefont {Haensel},\ and\ \citenamefont
  {Meyer}}]{douchinNuclearSurfaceCurvature2000}%
  \BibitemOpen
  \bibfield  {author} {\bibinfo {author} {\bibfnamefont {F.}~\bibnamefont
  {Douchin}}, \bibinfo {author} {\bibfnamefont {P.}~\bibnamefont {Haensel}},\
  and\ \bibinfo {author} {\bibfnamefont {J.}~\bibnamefont {Meyer}},\ }\bibfield
   {title} {\bibinfo {title} {Nuclear surface and curvature properties for
  {{SLy Skyrme}} forces and nuclei in the inner neutron-star crust},\ }\href
  {https://doi.org/10.1016/S0375-9474(99)00397-8} {\bibfield  {journal}
  {\bibinfo  {journal} {Nuclear Physics A}\ }\textbf {\bibinfo {volume}
  {665}},\ \bibinfo {pages} {419} (\bibinfo {year} {2000})}\BibitemShut
  {NoStop}%
\bibitem [{\citenamefont {Chamel}\ \emph {et~al.}(2022)\citenamefont {Chamel},
  \citenamefont {Pearson},\ and\ \citenamefont
  {Shchechilin}}]{chamelTherePastaNeutron2022}%
  \BibitemOpen
  \bibfield  {author} {\bibinfo {author} {\bibfnamefont {N.}~\bibnamefont
  {Chamel}}, \bibinfo {author} {\bibfnamefont {J.~M.}\ \bibnamefont
  {Pearson}},\ and\ \bibinfo {author} {\bibfnamefont {N.}~\bibnamefont
  {Shchechilin}},\ }\bibfield  {title} {\bibinfo {title} {Is there pasta in
  neutron stars?},\ }\href {https://doi.org/10.1051/epjconf/202227407013}
  {\bibfield  {journal} {\bibinfo  {journal} {EPJ Web of Conferences}\ }\textbf
  {\bibinfo {volume} {274}},\ \bibinfo {pages} {07013} (\bibinfo {year}
  {2022})}\BibitemShut {NoStop}%
\bibitem [{\citenamefont {{Bates}}\ and\ \citenamefont
  {{Fredrickson}}(1999)}]{Bates&Glenn_polymers99}%
  \BibitemOpen
  \bibfield  {author} {\bibinfo {author} {\bibfnamefont {F.~S.}\ \bibnamefont
  {{Bates}}}\ and\ \bibinfo {author} {\bibfnamefont {G.~H.}\ \bibnamefont
  {{Fredrickson}}},\ }\bibfield  {title} {\bibinfo {title} {{Block
  copolymers--designer soft materials}},\ }\href
  {https://doi.org/10.1063/1.882522} {\bibfield  {journal} {\bibinfo  {journal}
  {Physics Today}\ }\textbf {\bibinfo {volume} {52}},\ \bibinfo {pages} {32}
  (\bibinfo {year} {1999})}\BibitemShut {NoStop}%
\bibitem [{\citenamefont {Oyamatsu}\ \emph {et~al.}(1984)\citenamefont
  {Oyamatsu}, \citenamefont {Hashimoto},\ and\ \citenamefont
  {Yamada}}]{oyamatsuFurtherStudyNuclear1984}%
  \BibitemOpen
  \bibfield  {author} {\bibinfo {author} {\bibfnamefont {K.}~\bibnamefont
  {Oyamatsu}}, \bibinfo {author} {\bibfnamefont {M.-a.}\ \bibnamefont
  {Hashimoto}},\ and\ \bibinfo {author} {\bibfnamefont {M.}~\bibnamefont
  {Yamada}},\ }\bibfield  {title} {\bibinfo {title} {Further {{Study}} of the
  {{Nuclear Shape}} in {{High-Density Matter}}},\ }\href
  {https://doi.org/10.1143/PTP.72.373} {\bibfield  {journal} {\bibinfo
  {journal} {Progress of Theoretical Physics}\ }\textbf {\bibinfo {volume}
  {72}},\ \bibinfo {pages} {373} (\bibinfo {year} {1984})}\BibitemShut
  {NoStop}%
\bibitem [{\citenamefont {{Dinh Thi}}\ \emph {et~al.}(2021)\citenamefont {{Dinh
  Thi}}, \citenamefont {{Carreau}}, \citenamefont {{Fantina}},\ and\
  \citenamefont {{Gulminelli}}}]{DinhThi+21a}%
  \BibitemOpen
  \bibfield  {author} {\bibinfo {author} {\bibfnamefont {H.}~\bibnamefont
  {{Dinh Thi}}}, \bibinfo {author} {\bibfnamefont {T.}~\bibnamefont
  {{Carreau}}}, \bibinfo {author} {\bibfnamefont {A.~F.}\ \bibnamefont
  {{Fantina}}},\ and\ \bibinfo {author} {\bibfnamefont {F.}~\bibnamefont
  {{Gulminelli}}},\ }\bibfield  {title} {\bibinfo {title} {{Uncertainties in
  the pasta-phase properties of catalysed neutron stars}},\ }\href
  {https://doi.org/10.1051/0004-6361/202141192} {\bibfield  {journal} {\bibinfo
   {journal} {\aap}\ }\textbf {\bibinfo {volume} {654}},\ \bibinfo {eid} {A114}
  (\bibinfo {year} {2021})}\BibitemShut {NoStop}%
\bibitem [{\citenamefont {Douchin}\ and\ \citenamefont
  {Haensel}(2001)}]{douchinUnifiedEquationState2001}%
  \BibitemOpen
  \bibfield  {author} {\bibinfo {author} {\bibfnamefont {F.}~\bibnamefont
  {Douchin}}\ and\ \bibinfo {author} {\bibfnamefont {P.}~\bibnamefont
  {Haensel}},\ }\bibfield  {title} {\bibinfo {title} {A unified equation of
  state of dense matter and neutron star structure},\ }\href
  {https://doi.org/10.1051/0004-6361:20011402} {\bibfield  {journal} {\bibinfo
  {journal} {Astronomy \& Astrophysics}\ }\textbf {\bibinfo {volume} {380}},\
  \bibinfo {pages} {151} (\bibinfo {year} {2001})}\BibitemShut {NoStop}%
\bibitem [{\citenamefont {Shchechilin}\ \emph {et~al.}(2025)\citenamefont
  {Shchechilin}, \citenamefont {Chamel},\ and\ \citenamefont
  {Chugunov}}]{shchechilinFillingFractionsFormation2025}%
  \BibitemOpen
  \bibfield  {author} {\bibinfo {author} {\bibfnamefont {N.~N.}\ \bibnamefont
  {Shchechilin}}, \bibinfo {author} {\bibfnamefont {N.}~\bibnamefont
  {Chamel}},\ and\ \bibinfo {author} {\bibfnamefont {A.~I.}\ \bibnamefont
  {Chugunov}},\ }\bibfield  {title} {\bibinfo {title} {Filling fractions for
  the formation of nuclear pasta in neutron stars: Semiclassical vs liquid-drop
  predictions},\ }\href {https://doi.org/10.1140/epja/s10050-025-01594-6}
  {\bibfield  {journal} {\bibinfo  {journal} {The European Physical Journal A}\
  }\textbf {\bibinfo {volume} {61}},\ \bibinfo {pages} {132} (\bibinfo {year}
  {2025})}\BibitemShut {NoStop}%
\bibitem [{\citenamefont {Mu{\~n}oz}\ and\ \citenamefont
  {L{\'o}pez}(2024)}]{munozPhaseDiagramNuclear2024}%
  \BibitemOpen
  \bibfield  {author} {\bibinfo {author} {\bibfnamefont {J.~A.}\ \bibnamefont
  {Mu{\~n}oz}}\ and\ \bibinfo {author} {\bibfnamefont {J.~A.}\ \bibnamefont
  {L{\'o}pez}},\ }\bibfield  {title} {\bibinfo {title} {Phase {{Diagram}} of
  {{Nuclear Pastas}} in {{Neutron Star Crusts}}},\ }\href
  {https://doi.org/10.3390/dynamics4010009} {\bibfield  {journal} {\bibinfo
  {journal} {Dynamics}\ }\textbf {\bibinfo {volume} {4}},\ \bibinfo {pages}
  {157} (\bibinfo {year} {2024})}\BibitemShut {NoStop}%
\bibitem [{\citenamefont {Caplan}\ and\ \citenamefont
  {Horowitz}(2017)}]{caplanAstromaterialScienceNuclear2017}%
  \BibitemOpen
  \bibfield  {author} {\bibinfo {author} {\bibfnamefont {M.~E.}\ \bibnamefont
  {Caplan}}\ and\ \bibinfo {author} {\bibfnamefont {C.~J.}\ \bibnamefont
  {Horowitz}},\ }\bibfield  {title} {\bibinfo {title} {Astromaterial
  {{Science}} and {{Nuclear Pasta}}},\ }\href
  {https://doi.org/10.1103/RevModPhys.89.041002} {\bibfield  {journal}
  {\bibinfo  {journal} {Reviews of Modern Physics}\ }\textbf {\bibinfo {volume}
  {89}},\ \bibinfo {pages} {041002} (\bibinfo {year} {2017})},\ \Eprint
  {https://arxiv.org/abs/1606.03646} {arXiv:1606.03646 [astro-ph,
  physics:cond-mat, physics:nucl-th]} \BibitemShut {NoStop}%
\bibitem [{\citenamefont {Berry}\ \emph {et~al.}(2016)\citenamefont {Berry},
  \citenamefont {Caplan}, \citenamefont {Horowitz}, \citenamefont {Huber},\
  and\ \citenamefont {Schneider}}]{berryParkinggarageStructuresNuclear2016}%
  \BibitemOpen
  \bibfield  {author} {\bibinfo {author} {\bibfnamefont {D.~K.}\ \bibnamefont
  {Berry}}, \bibinfo {author} {\bibfnamefont {M.~E.}\ \bibnamefont {Caplan}},
  \bibinfo {author} {\bibfnamefont {C.~J.}\ \bibnamefont {Horowitz}}, \bibinfo
  {author} {\bibfnamefont {G.}~\bibnamefont {Huber}},\ and\ \bibinfo {author}
  {\bibfnamefont {A.~S.}\ \bibnamefont {Schneider}},\ }\bibfield  {title}
  {\bibinfo {title} {``{{Parking-garage}}'' structures in nuclear astrophysics
  and cellular biophysics},\ }\href
  {https://doi.org/10.1103/PhysRevC.94.055801} {\bibfield  {journal} {\bibinfo
  {journal} {Physical Review C}\ }\textbf {\bibinfo {volume} {94}},\ \bibinfo
  {pages} {055801} (\bibinfo {year} {2016})}\BibitemShut {NoStop}%
\bibitem [{\citenamefont {Schneider}\ \emph {et~al.}(2014)\citenamefont
  {Schneider}, \citenamefont {Berry}, \citenamefont {Briggs}, \citenamefont
  {Caplan},\ and\ \citenamefont {Horowitz}}]{schneiderNuclearWaffles2014}%
  \BibitemOpen
  \bibfield  {author} {\bibinfo {author} {\bibfnamefont {A.~S.}\ \bibnamefont
  {Schneider}}, \bibinfo {author} {\bibfnamefont {D.~K.}\ \bibnamefont
  {Berry}}, \bibinfo {author} {\bibfnamefont {C.~M.}\ \bibnamefont {Briggs}},
  \bibinfo {author} {\bibfnamefont {M.~E.}\ \bibnamefont {Caplan}},\ and\
  \bibinfo {author} {\bibfnamefont {C.~J.}\ \bibnamefont {Horowitz}},\
  }\bibfield  {title} {\bibinfo {title} {Nuclear {{Waffles}}},\ }\href
  {https://doi.org/10.1103/PhysRevC.90.055805} {\bibfield  {journal} {\bibinfo
  {journal} {Physical Review C}\ }\textbf {\bibinfo {volume} {90}},\ \bibinfo
  {pages} {055805} (\bibinfo {year} {2014})},\ \Eprint
  {https://arxiv.org/abs/1409.2551} {arXiv:1409.2551 [astro-ph,
  physics:nucl-th]} \BibitemShut {NoStop}%
\bibitem [{\citenamefont {Scamps}\ and\ \citenamefont
  {Simenel}(2019)}]{Scamps&Simenel19}%
  \BibitemOpen
  \bibfield  {author} {\bibinfo {author} {\bibfnamefont {G.}~\bibnamefont
  {Scamps}}\ and\ \bibinfo {author} {\bibfnamefont {C.}~\bibnamefont
  {Simenel}},\ }\bibfield  {title} {\bibinfo {title} {Effect of shell structure
  on the fission of sub-lead nuclei},\ }\href
  {https://doi.org/10.1103/PhysRevC.100.041602} {\bibfield  {journal} {\bibinfo
   {journal} {Phys. Rev. C}\ }\textbf {\bibinfo {volume} {100}},\ \bibinfo
  {pages} {041602(R)} (\bibinfo {year} {2019})}\BibitemShut {NoStop}%
\bibitem [{\citenamefont {{Nazarewicz}}(2018)}]{Nazarewicz18}%
  \BibitemOpen
  \bibfield  {author} {\bibinfo {author} {\bibfnamefont {W.}~\bibnamefont
  {{Nazarewicz}}},\ }\bibfield  {title} {\bibinfo {title} {{The limits of
  nuclear mass and charge}},\ }\href
  {https://doi.org/10.1038/s41567-018-0163-3} {\bibfield  {journal} {\bibinfo
  {journal} {Nature Physics}\ }\textbf {\bibinfo {volume} {14}},\ \bibinfo
  {pages} {537} (\bibinfo {year} {2018})}\BibitemShut {NoStop}%
\bibitem [{\citenamefont {{Bender}}\ \emph {et~al.}(2003)\citenamefont
  {{Bender}}, \citenamefont {{Heenen}},\ and\ \citenamefont
  {{Reinhard}}}]{Bender+2003}%
  \BibitemOpen
  \bibfield  {author} {\bibinfo {author} {\bibfnamefont {M.}~\bibnamefont
  {{Bender}}}, \bibinfo {author} {\bibfnamefont {P.-H.}\ \bibnamefont
  {{Heenen}}},\ and\ \bibinfo {author} {\bibfnamefont {P.-G.}\ \bibnamefont
  {{Reinhard}}},\ }\bibfield  {title} {\bibinfo {title} {{Self-consistent
  mean-field models for nuclear structure}},\ }\href
  {https://doi.org/10.1103/RevModPhys.75.121} {\bibfield  {journal} {\bibinfo
  {journal} {Reviews of Modern Physics}\ }\textbf {\bibinfo {volume} {75}},\
  \bibinfo {pages} {121} (\bibinfo {year} {2003})}\BibitemShut {NoStop}%
\bibitem [{\citenamefont {Pearson}\ and\ \citenamefont
  {Chamel}(2022)}]{pearsonUnifiedEquationsState2022}%
  \BibitemOpen
  \bibfield  {author} {\bibinfo {author} {\bibfnamefont {J.~M.}\ \bibnamefont
  {Pearson}}\ and\ \bibinfo {author} {\bibfnamefont {N.}~\bibnamefont
  {Chamel}},\ }\bibfield  {title} {\bibinfo {title} {Unified equations of state
  for cold nonaccreting neutron stars with {{Brussels-Montreal}} functionals.
  {{III}}. {{Inclusion}} of microscopic corrections to pasta phases},\ }\href
  {https://doi.org/10.1103/PhysRevC.105.015803} {\bibfield  {journal} {\bibinfo
   {journal} {Physical Review C}\ }\textbf {\bibinfo {volume} {105}},\ \bibinfo
  {pages} {015803} (\bibinfo {year} {2022})}\BibitemShut {NoStop}%
\bibitem [{\citenamefont {Shchechilin}\ \emph {et~al.}(2023)\citenamefont
  {Shchechilin}, \citenamefont {Chamel},\ and\ \citenamefont
  {Pearson}}]{shchechilinUnifiedEquationsState2023}%
  \BibitemOpen
  \bibfield  {author} {\bibinfo {author} {\bibfnamefont {N.~N.}\ \bibnamefont
  {Shchechilin}}, \bibinfo {author} {\bibfnamefont {N.}~\bibnamefont
  {Chamel}},\ and\ \bibinfo {author} {\bibfnamefont {J.~M.}\ \bibnamefont
  {Pearson}},\ }\bibfield  {title} {\bibinfo {title} {Unified equations of
  state for cold nonaccreting neutron stars with {{Brussels-Montreal}}
  functionals. {{IV}}. {{Role}} of the symmetry energy in pasta phases},\
  }\href {https://doi.org/10.1103/PhysRevC.108.025805} {\bibfield  {journal}
  {\bibinfo  {journal} {Physical Review C}\ }\textbf {\bibinfo {volume}
  {108}},\ \bibinfo {pages} {025805} (\bibinfo {year} {2023})}\BibitemShut
  {NoStop}%
\bibitem [{\citenamefont {Shchechilin}\ \emph {et~al.}(2024)\citenamefont
  {Shchechilin}, \citenamefont {Chamel}, \citenamefont {Pearson}, \citenamefont
  {Chugunov},\ and\ \citenamefont
  {Potekhin}}]{shchechilinUnifiedEquationsState2024}%
  \BibitemOpen
  \bibfield  {author} {\bibinfo {author} {\bibfnamefont {N.~N.}\ \bibnamefont
  {Shchechilin}}, \bibinfo {author} {\bibfnamefont {N.}~\bibnamefont {Chamel}},
  \bibinfo {author} {\bibfnamefont {J.~M.}\ \bibnamefont {Pearson}}, \bibinfo
  {author} {\bibfnamefont {A.~I.}\ \bibnamefont {Chugunov}},\ and\ \bibinfo
  {author} {\bibfnamefont {A.~Y.}\ \bibnamefont {Potekhin}},\ }\bibfield
  {title} {\bibinfo {title} {Unified equations of state for cold nonaccreting
  neutron stars with {{Brussels-Montreal}} functionals. {{V}}. {{Improved}}
  parametrization of the nucleon density distributions},\ }\href
  {https://doi.org/10.1103/PhysRevC.109.055802} {\bibfield  {journal} {\bibinfo
   {journal} {Physical Review C}\ }\textbf {\bibinfo {volume} {109}},\ \bibinfo
  {pages} {055802} (\bibinfo {year} {2024})}\BibitemShut {NoStop}%
\bibitem [{\citenamefont {Magierski}\ and\ \citenamefont
  {Heenen}(2002)}]{magierskiStructureInnerCrust2002}%
  \BibitemOpen
  \bibfield  {author} {\bibinfo {author} {\bibfnamefont {P.}~\bibnamefont
  {Magierski}}\ and\ \bibinfo {author} {\bibfnamefont {P.-H.}\ \bibnamefont
  {Heenen}},\ }\bibfield  {title} {\bibinfo {title} {Structure of the inner
  crust of neutron stars: {{Crystal}} lattice or disordered phase?},\ }\href
  {https://doi.org/10.1103/PhysRevC.65.045804} {\bibfield  {journal} {\bibinfo
  {journal} {Physical Review C}\ }\textbf {\bibinfo {volume} {65}},\ \bibinfo
  {pages} {045804} (\bibinfo {year} {2002})}\BibitemShut {NoStop}%
\bibitem [{\citenamefont {G{\"o}gelein}\ and\ \citenamefont
  {M{\"u}ther}(2007)}]{gogeleinNuclearMatterCrust2007}%
  \BibitemOpen
  \bibfield  {author} {\bibinfo {author} {\bibfnamefont {P.}~\bibnamefont
  {G{\"o}gelein}}\ and\ \bibinfo {author} {\bibfnamefont {H.}~\bibnamefont
  {M{\"u}ther}},\ }\bibfield  {title} {\bibinfo {title} {Nuclear matter in the
  crust of neutron stars},\ }\href {https://doi.org/10.1103/PhysRevC.76.024312}
  {\bibfield  {journal} {\bibinfo  {journal} {Physical Review C}\ }\textbf
  {\bibinfo {volume} {76}},\ \bibinfo {pages} {024312} (\bibinfo {year}
  {2007})}\BibitemShut {NoStop}%
\bibitem [{\citenamefont {Fattoyev}\ \emph {et~al.}(2017)\citenamefont
  {Fattoyev}, \citenamefont {Horowitz},\ and\ \citenamefont
  {Schuetrumpf}}]{fattoyevQuantumNuclearPasta2017}%
  \BibitemOpen
  \bibfield  {author} {\bibinfo {author} {\bibfnamefont {F.~J.}\ \bibnamefont
  {Fattoyev}}, \bibinfo {author} {\bibfnamefont {C.~J.}\ \bibnamefont
  {Horowitz}},\ and\ \bibinfo {author} {\bibfnamefont {B.}~\bibnamefont
  {Schuetrumpf}},\ }\bibfield  {title} {\bibinfo {title} {Quantum nuclear pasta
  and nuclear symmetry energy},\ }\href
  {https://doi.org/10.1103/PhysRevC.95.055804} {\bibfield  {journal} {\bibinfo
  {journal} {Physical Review C}\ }\textbf {\bibinfo {volume} {95}},\ \bibinfo
  {pages} {055804} (\bibinfo {year} {2017})}\BibitemShut {NoStop}%
\bibitem [{\citenamefont {Newton}\ \emph {et~al.}(2022)\citenamefont {Newton},
  \citenamefont {Kaltenborn}, \citenamefont {Cantu}, \citenamefont {Wang},
  \citenamefont {Stinson},\ and\ \citenamefont
  {Stone}}]{newtonGlassyQuantumNuclear2022}%
  \BibitemOpen
  \bibfield  {author} {\bibinfo {author} {\bibfnamefont {W.~G.}\ \bibnamefont
  {Newton}}, \bibinfo {author} {\bibfnamefont {M.~A.}\ \bibnamefont
  {Kaltenborn}}, \bibinfo {author} {\bibfnamefont {S.}~\bibnamefont {Cantu}},
  \bibinfo {author} {\bibfnamefont {S.}~\bibnamefont {Wang}}, \bibinfo {author}
  {\bibfnamefont {A.}~\bibnamefont {Stinson}},\ and\ \bibinfo {author}
  {\bibfnamefont {J.~R.}\ \bibnamefont {Stone}},\ }\bibfield  {title} {\bibinfo
  {title} {Glassy quantum nuclear pasta in neutron star crusts},\ }\href
  {https://doi.org/10.1103/PhysRevC.105.025806} {\bibfield  {journal} {\bibinfo
   {journal} {Physical Review C}\ }\textbf {\bibinfo {volume} {105}},\ \bibinfo
  {pages} {025806} (\bibinfo {year} {2022})},\ \Eprint
  {https://arxiv.org/abs/2104.11835} {arXiv:2104.11835 [astro-ph,
  physics:nucl-th]} \BibitemShut {NoStop}%
\bibitem [{\citenamefont {Chamel}(2012)}]{chamelNeutronConductionInner2012}%
  \BibitemOpen
  \bibfield  {author} {\bibinfo {author} {\bibfnamefont {N.}~\bibnamefont
  {Chamel}},\ }\bibfield  {title} {\bibinfo {title} {Neutron conduction in the
  inner crust of a neutron star in the framework of the band theory of
  solids},\ }\href {https://doi.org/10.1103/PhysRevC.85.035801} {\bibfield
  {journal} {\bibinfo  {journal} {Physical Review C}\ }\textbf {\bibinfo
  {volume} {85}},\ \bibinfo {pages} {035801} (\bibinfo {year}
  {2012})}\BibitemShut {NoStop}%
\bibitem [{\citenamefont {Kashiwaba}\ and\ \citenamefont
  {Nakatsukasa}(2019)}]{kashiwabaSelfconsistentBandCalculation2019}%
  \BibitemOpen
  \bibfield  {author} {\bibinfo {author} {\bibfnamefont {Y.}~\bibnamefont
  {Kashiwaba}}\ and\ \bibinfo {author} {\bibfnamefont {T.}~\bibnamefont
  {Nakatsukasa}},\ }\bibfield  {title} {\bibinfo {title} {Self-consistent band
  calculation of the slab phase in the neutron-star crust},\ }\href
  {https://doi.org/10.1103/PhysRevC.100.035804} {\bibfield  {journal} {\bibinfo
   {journal} {Physical Review C}\ }\textbf {\bibinfo {volume} {100}},\ \bibinfo
  {pages} {035804} (\bibinfo {year} {2019})}\BibitemShut {NoStop}%
\bibitem [{\citenamefont {Almirante}\ and\ \citenamefont
  {Urban}(2024)}]{almiranteSuperfluidFractionRod2024a}%
  \BibitemOpen
  \bibfield  {author} {\bibinfo {author} {\bibfnamefont {G.}~\bibnamefont
  {Almirante}}\ and\ \bibinfo {author} {\bibfnamefont {M.}~\bibnamefont
  {Urban}},\ }\bibfield  {title} {\bibinfo {title} {Superfluid fraction in the
  rod phase of the inner crust of neutron stars},\ }\href
  {https://doi.org/10.1103/PhysRevC.110.065802} {\bibfield  {journal} {\bibinfo
   {journal} {Physical Review C}\ }\textbf {\bibinfo {volume} {110}},\ \bibinfo
  {pages} {065802} (\bibinfo {year} {2024})}\BibitemShut {NoStop}%
\bibitem [{\citenamefont {Yoshimura}\ and\ \citenamefont
  {Sekizawa}(2026)}]{yoshimuraSuperfluidBandTheory2026}%
  \BibitemOpen
  \bibfield  {author} {\bibinfo {author} {\bibfnamefont {K.}~\bibnamefont
  {Yoshimura}}\ and\ \bibinfo {author} {\bibfnamefont {K.}~\bibnamefont
  {Sekizawa}},\ }\href {https://doi.org/10.48550/arXiv.2601.13636} {\bibinfo
  {title} {Superfluid {{Band Theory}} for the {{Rod Phase}} in the {{Magnetized
  Inner Crust Matter}}: {{Entrainment}}, {{Spin-orbit Coupling}},
  {{Spin-triplet Pairing}}}} (\bibinfo {year} {2026}),\ \Eprint
  {https://arxiv.org/abs/2601.13636} {arXiv:2601.13636 [nucl-th]} \BibitemShut
  {NoStop}%
\bibitem [{\citenamefont {Schuetrumpf}\ and\ \citenamefont
  {Nazarewicz}(2015)}]{schuetrumpfTwistaveragedBoundaryConditions2015}%
  \BibitemOpen
  \bibfield  {author} {\bibinfo {author} {\bibfnamefont {B.}~\bibnamefont
  {Schuetrumpf}}\ and\ \bibinfo {author} {\bibfnamefont {W.}~\bibnamefont
  {Nazarewicz}},\ }\bibfield  {title} {\bibinfo {title} {Twist-averaged
  boundary conditions for nuclear pasta {{Hartree-Fock}} calculations},\ }\href
  {https://doi.org/10.1103/PhysRevC.92.045806} {\bibfield  {journal} {\bibinfo
  {journal} {Physical Review C}\ }\textbf {\bibinfo {volume} {92}},\ \bibinfo
  {pages} {045806} (\bibinfo {year} {2015})},\ \Eprint
  {https://arxiv.org/abs/1508.06611} {arXiv:1508.06611 [astro-ph,
  physics:nucl-th]} \BibitemShut {NoStop}%
\bibitem [{\citenamefont {Bonche}\ \emph {et~al.}(2005)\citenamefont {Bonche},
  \citenamefont {Flocard},\ and\ \citenamefont
  {Heenen}}]{boncheSolutionSkyrmeHF2005}%
  \BibitemOpen
  \bibfield  {author} {\bibinfo {author} {\bibfnamefont {P.}~\bibnamefont
  {Bonche}}, \bibinfo {author} {\bibfnamefont {H.}~\bibnamefont {Flocard}},\
  and\ \bibinfo {author} {\bibfnamefont {P.~H.}\ \bibnamefont {Heenen}},\
  }\bibfield  {title} {\bibinfo {title} {Solution of the {{Skyrme HF}} ~ + ~
  {{BCS}} equation on a {{3D}} mesh},\ }\href
  {https://doi.org/10.1016/j.cpc.2005.05.001} {\bibfield  {journal} {\bibinfo
  {journal} {Computer Physics Communications}\ }\textbf {\bibinfo {volume}
  {171}},\ \bibinfo {pages} {49} (\bibinfo {year} {2005})}\BibitemShut
  {NoStop}%
\bibitem [{\citenamefont {Ryssens}\ \emph {et~al.}(2015)\citenamefont
  {Ryssens}, \citenamefont {Hellemans}, \citenamefont {Bender},\ and\
  \citenamefont {Heenen}}]{ryssensSolutionSkyrmeHF+BCS2015}%
  \BibitemOpen
  \bibfield  {author} {\bibinfo {author} {\bibfnamefont {W.}~\bibnamefont
  {Ryssens}}, \bibinfo {author} {\bibfnamefont {V.}~\bibnamefont {Hellemans}},
  \bibinfo {author} {\bibfnamefont {M.}~\bibnamefont {Bender}},\ and\ \bibinfo
  {author} {\bibfnamefont {P.~H.}\ \bibnamefont {Heenen}},\ }\bibfield  {title}
  {\bibinfo {title} {Solution of the {{Skyrme}}--{{HF}}+{{BCS}} equation on a
  {{3D}} mesh, {{II}}: {{A}} new version of the {{Ev8}} code},\ }\href
  {https://doi.org/10.1016/j.cpc.2014.10.001} {\bibfield  {journal} {\bibinfo
  {journal} {Computer Physics Communications}\ }\textbf {\bibinfo {volume}
  {187}},\ \bibinfo {pages} {175} (\bibinfo {year} {2015})}\BibitemShut
  {NoStop}%
\bibitem [{\citenamefont {Ryssens}\ and\ \citenamefont
  {Bender}(2026)}]{Ryssens2026MOCCa}%
  \BibitemOpen
  \bibfield  {author} {\bibinfo {author} {\bibfnamefont {W.}~\bibnamefont
  {Ryssens}}\ and\ \bibinfo {author} {\bibfnamefont {M.}~\bibnamefont
  {Bender}},\ }\href@noop {} {\bibinfo {title} {{MOCCa}}},\ \bibinfo
  {howpublished} {Zenodo,
  \href{https://doi.org/10.5281/zenodo.20931652}{10.5281/zenodo.20931652}}
  (\bibinfo {year} {2026})\BibitemShut {NoStop}%
\bibitem [{\citenamefont {Afibuzzaman}\ \emph {et~al.}(2018)\citenamefont
  {Afibuzzaman}, \citenamefont {Schuetrumpf},\ and\ \citenamefont
  {Aktulga}}]{afibuzzamanScalableNuclearDensity2018}%
  \BibitemOpen
  \bibfield  {author} {\bibinfo {author} {\bibfnamefont {M.}~\bibnamefont
  {Afibuzzaman}}, \bibinfo {author} {\bibfnamefont {B.}~\bibnamefont
  {Schuetrumpf}},\ and\ \bibinfo {author} {\bibfnamefont {H.~M.}\ \bibnamefont
  {Aktulga}},\ }\bibfield  {title} {\bibinfo {title} {Scalable nuclear density
  functional theory with {{Sky3D}}},\ }\href
  {https://doi.org/10.1016/j.cpc.2017.10.009} {\bibfield  {journal} {\bibinfo
  {journal} {Computer Physics Communications}\ }\textbf {\bibinfo {volume}
  {223}},\ \bibinfo {pages} {34} (\bibinfo {year} {2018})}\BibitemShut
  {NoStop}%
\bibitem [{\citenamefont {Grams}\ \emph {et~al.}(2025)\citenamefont {Grams},
  \citenamefont {Shchechilin}, \citenamefont {{S{\'a}nchez-Fern{\'a}ndez}},
  \citenamefont {Ryssens}, \citenamefont {Chamel},\ and\ \citenamefont
  {Goriely}}]{gramsSkyrmeHartreeFock2025}%
  \BibitemOpen
  \bibfield  {author} {\bibinfo {author} {\bibfnamefont {G.}~\bibnamefont
  {Grams}}, \bibinfo {author} {\bibfnamefont {N.~N.}\ \bibnamefont
  {Shchechilin}}, \bibinfo {author} {\bibfnamefont {A.}~\bibnamefont
  {{S{\'a}nchez-Fern{\'a}ndez}}}, \bibinfo {author} {\bibfnamefont
  {W.}~\bibnamefont {Ryssens}}, \bibinfo {author} {\bibfnamefont
  {N.}~\bibnamefont {Chamel}},\ and\ \bibinfo {author} {\bibfnamefont
  {S.}~\bibnamefont {Goriely}},\ }\bibfield  {title} {\bibinfo {title}
  {Skyrme--{{Hartree}}--{{Fock}}--{{Bogoliubov}} mass models on a {{3D}} mesh:
  {{IV}}. {{Improved}} description of the isospin dependence of pairing},\
  }\href {https://doi.org/10.1140/epja/s10050-025-01503-x} {\bibfield
  {journal} {\bibinfo  {journal} {The European Physical Journal A}\ }\textbf
  {\bibinfo {volume} {61}},\ \bibinfo {pages} {35} (\bibinfo {year}
  {2025})}\BibitemShut {NoStop}%
\bibitem [{Note1()}]{Note1}%
  \BibitemOpen
  \bibinfo {note} {Our numerical set-up enforces a hexagonal lattice that is
  slightly deformed; the energy we compute for this type of pasta is thus an
  upper bound.}\BibitemShut {Stop}%
\bibitem [{\citenamefont {Schuetrumpf}\ \emph {et~al.}(2019)\citenamefont
  {Schuetrumpf}, \citenamefont {{Mart{\'i}nez-Pinedo}}, \citenamefont
  {Afibuzzaman},\ and\ \citenamefont
  {Aktulga}}]{schuetrumpfSurveyNuclearPasta2019}%
  \BibitemOpen
  \bibfield  {author} {\bibinfo {author} {\bibfnamefont {B.}~\bibnamefont
  {Schuetrumpf}}, \bibinfo {author} {\bibfnamefont {G.}~\bibnamefont
  {{Mart{\'i}nez-Pinedo}}}, \bibinfo {author} {\bibfnamefont {{\relax
  Md}.}~\bibnamefont {Afibuzzaman}},\ and\ \bibinfo {author} {\bibfnamefont
  {H.~M.}\ \bibnamefont {Aktulga}},\ }\bibfield  {title} {\bibinfo {title}
  {Survey of nuclear pasta in the intermediate-density regime: {{Shapes}} and
  energies},\ }\href {https://doi.org/10.1103/PhysRevC.100.045806} {\bibfield
  {journal} {\bibinfo  {journal} {Physical Review C}\ }\textbf {\bibinfo
  {volume} {100}},\ \bibinfo {pages} {045806} (\bibinfo {year}
  {2019})}\BibitemShut {NoStop}%
\bibitem [{\citenamefont {Schuetrumpf}\ \emph {et~al.}(2013)\citenamefont
  {Schuetrumpf}, \citenamefont {Klatt}, \citenamefont {Iida}, \citenamefont
  {Maruhn}, \citenamefont {Mecke},\ and\ \citenamefont
  {Reinhard}}]{schuetrumpfTimedependentHartreeFockApproach2013}%
  \BibitemOpen
  \bibfield  {author} {\bibinfo {author} {\bibfnamefont {B.}~\bibnamefont
  {Schuetrumpf}}, \bibinfo {author} {\bibfnamefont {M.~A.}\ \bibnamefont
  {Klatt}}, \bibinfo {author} {\bibfnamefont {K.}~\bibnamefont {Iida}},
  \bibinfo {author} {\bibfnamefont {J.~A.}\ \bibnamefont {Maruhn}}, \bibinfo
  {author} {\bibfnamefont {K.}~\bibnamefont {Mecke}},\ and\ \bibinfo {author}
  {\bibfnamefont {P.-G.}\ \bibnamefont {Reinhard}},\ }\bibfield  {title}
  {\bibinfo {title} {Time-dependent {{Hartree-Fock}} approach to nuclear
  ``pasta'' at finite temperature},\ }\href
  {https://doi.org/10.1103/PhysRevC.87.055805} {\bibfield  {journal} {\bibinfo
  {journal} {Physical Review C}\ }\textbf {\bibinfo {volume} {87}},\ \bibinfo
  {pages} {055805} (\bibinfo {year} {2013})}\BibitemShut {NoStop}%
\bibitem [{\citenamefont {{Okamoto}}\ \emph {et~al.}(2013)\citenamefont
  {{Okamoto}}, \citenamefont {{Maruyama}}, \citenamefont {{Yabana}},\ and\
  \citenamefont {{Tatsumi}}}]{Okamoto+13}%
  \BibitemOpen
  \bibfield  {author} {\bibinfo {author} {\bibfnamefont {M.}~\bibnamefont
  {{Okamoto}}}, \bibinfo {author} {\bibfnamefont {T.}~\bibnamefont
  {{Maruyama}}}, \bibinfo {author} {\bibfnamefont {K.}~\bibnamefont
  {{Yabana}}},\ and\ \bibinfo {author} {\bibfnamefont {T.}~\bibnamefont
  {{Tatsumi}}},\ }\bibfield  {title} {\bibinfo {title} {{Nuclear ``pasta''
  structures in low-density nuclear matter and properties of the neutron-star
  crust}},\ }\href {https://doi.org/10.1103/PhysRevC.88.025801} {\bibfield
  {journal} {\bibinfo  {journal} {\prc}\ }\textbf {\bibinfo {volume} {88}},\
  \bibinfo {eid} {025801} (\bibinfo {year} {2013})}\BibitemShut {NoStop}%
\bibitem [{\citenamefont {Nakamura}\ and\ \citenamefont
  {Sekizawa}(2026)}]{nakamuraThreedimensionalOrbitalfreeDensity2026}%
  \BibitemOpen
  \bibfield  {author} {\bibinfo {author} {\bibfnamefont {Y.}~\bibnamefont
  {Nakamura}}\ and\ \bibinfo {author} {\bibfnamefont {K.}~\bibnamefont
  {Sekizawa}},\ }\href@noop {} {\bibinfo {title} {Three-dimensional
  orbital-free density functional theory description of nuclear pasta in the
  inner crust of neutron stars}},\ \bibinfo {howpublished}
  {https://arxiv.org/abs/2605.28783v1} (\bibinfo {year} {2026})\BibitemShut
  {NoStop}%
\bibitem [{\citenamefont {{Alba-Arroyo}}\ \emph {et~al.}(2025)\citenamefont
  {{Alba-Arroyo}}, \citenamefont {P{\k e}cak}, \citenamefont {Forbes},\ and\
  \citenamefont {Wlaz{\l}owski}}]{alba-arroyoLocalQuantumFriction2025}%
  \BibitemOpen
  \bibfield  {author} {\bibinfo {author} {\bibfnamefont {J.~E.}\ \bibnamefont
  {{Alba-Arroyo}}}, \bibinfo {author} {\bibfnamefont {D.}~\bibnamefont {P{\k
  e}cak}}, \bibinfo {author} {\bibfnamefont {M.~M.}\ \bibnamefont {Forbes}},\
  and\ \bibinfo {author} {\bibfnamefont {G.}~\bibnamefont {Wlaz{\l}owski}},\
  }\href {https://doi.org/10.48550/arXiv.2512.12866} {\bibinfo {title} {Local
  {{Quantum Friction}} with {{Pairing}}: {{Unitary Dissipation}} in {{Large
  Fermi Systems}}}} (\bibinfo {year} {2025}),\ \Eprint
  {https://arxiv.org/abs/2512.12866} {arXiv:2512.12866 [nucl-th]} \BibitemShut
  {NoStop}%
\bibitem [{\citenamefont {Chamel}\ \emph {et~al.}(2008)\citenamefont {Chamel},
  \citenamefont {Goriely},\ and\ \citenamefont
  {Pearson}}]{chamelFurtherExplorationsSkyrmeHartreeFockBogoliubov2008}%
  \BibitemOpen
  \bibfield  {author} {\bibinfo {author} {\bibfnamefont {N.}~\bibnamefont
  {Chamel}}, \bibinfo {author} {\bibfnamefont {S.}~\bibnamefont {Goriely}},\
  and\ \bibinfo {author} {\bibfnamefont {J.~M.}\ \bibnamefont {Pearson}},\
  }\bibfield  {title} {\bibinfo {title} {Further explorations of
  {{Skyrme-Hartree-Fock-Bogoliubov}} mass formulas. {{IX}}: {{Constraint}} of
  pairing force to \$\textasciicircum{{1S}}\_0\$ neutron-matter gap},\ }\href
  {https://doi.org/10.1016/j.nuclphysa.2008.08.015} {\bibfield  {journal}
  {\bibinfo  {journal} {Nuclear Physics A}\ }\textbf {\bibinfo {volume}
  {812}},\ \bibinfo {pages} {72} (\bibinfo {year} {2008})},\ \Eprint
  {https://arxiv.org/abs/0809.0447} {arXiv:0809.0447 [nucl-th]} \BibitemShut
  {NoStop}%
\bibitem [{\citenamefont {Shchechilin}\ \emph {et~al.}(2026)\citenamefont
  {Shchechilin}, \citenamefont {Ryssens}, \citenamefont {Chamel},\ and\
  \citenamefont {Goriely}}]{Shchechilin2026data}%
  \BibitemOpen
  \bibfield  {author} {\bibinfo {author} {\bibfnamefont {N.}~\bibnamefont
  {Shchechilin}}, \bibinfo {author} {\bibfnamefont {W.}~\bibnamefont
  {Ryssens}}, \bibinfo {author} {\bibfnamefont {N.}~\bibnamefont {Chamel}},\
  and\ \bibinfo {author} {\bibfnamefont {S.}~\bibnamefont {Goriely}},\
  }\href@noop {} {\bibinfo {title} {Large-scale quantum simulations of nuclear
  pasta in neutron stars}},\ \bibinfo {howpublished} {Zenodo dataset,
  \href{https://doi.org/10.5281/zenodo.23049809}{doi:10.5281/zenodo.23049809}}
  (\bibinfo {year} {2026})\BibitemShut {NoStop}%
\bibitem [{\citenamefont {P{\c e}cak}\ \emph {et~al.}(2024)\citenamefont {P{\c
  e}cak}, \citenamefont {Zdanowicz}, \citenamefont {Chamel}, \citenamefont
  {Magierski},\ and\ \citenamefont
  {Wlaz{\l}owski}}]{pecakTimedependentNuclearEnergydensity2024a}%
  \BibitemOpen
  \bibfield  {author} {\bibinfo {author} {\bibfnamefont {D.}~\bibnamefont {P{\c
  e}cak}}, \bibinfo {author} {\bibfnamefont {A.}~\bibnamefont {Zdanowicz}},
  \bibinfo {author} {\bibfnamefont {N.}~\bibnamefont {Chamel}}, \bibinfo
  {author} {\bibfnamefont {P.}~\bibnamefont {Magierski}},\ and\ \bibinfo
  {author} {\bibfnamefont {G.}~\bibnamefont {Wlaz{\l}owski}},\ }\bibfield
  {title} {\bibinfo {title} {Time-dependent nuclear energy-density functional
  theory toolkit for neutron star crust: {{Dynamics}} of a nucleus in a neutron
  superfluid},\ }\href {https://doi.org/10.1103/PhysRevX.14.041054} {\bibfield
  {journal} {\bibinfo  {journal} {Physical Review X}\ }\textbf {\bibinfo
  {volume} {14}},\ \bibinfo {pages} {041054} (\bibinfo {year} {2024})},\
  \Eprint {https://arxiv.org/abs/2403.17499} {arXiv:2403.17499 [nucl-th]}
  \BibitemShut {NoStop}%
\bibitem [{\citenamefont {{Almirante}}\ and\ \citenamefont
  {{Urban}}(2024)}]{2024PhRvC.110f5802A}%
  \BibitemOpen
  \bibfield  {author} {\bibinfo {author} {\bibfnamefont {G.}~\bibnamefont
  {{Almirante}}}\ and\ \bibinfo {author} {\bibfnamefont {M.}~\bibnamefont
  {{Urban}}},\ }\bibfield  {title} {\bibinfo {title} {{Superfluid fraction in
  the rod phase of the inner crust of neutron stars}},\ }\href
  {https://doi.org/10.1103/PhysRevC.110.065802} {\bibfield  {journal} {\bibinfo
   {journal} {\prc}\ }\textbf {\bibinfo {volume} {110}},\ \bibinfo {eid}
  {065802} (\bibinfo {year} {2024})}\BibitemShut {NoStop}%
\bibitem [{\citenamefont {Antonelli}\ \emph {et~al.}(2022)\citenamefont
  {Antonelli}, \citenamefont {Montoli},\ and\ \citenamefont
  {Pizzochero}}]{antonelliInsightsPhysicsNeutron2022}%
  \BibitemOpen
  \bibfield  {author} {\bibinfo {author} {\bibfnamefont {M.}~\bibnamefont
  {Antonelli}}, \bibinfo {author} {\bibfnamefont {A.}~\bibnamefont {Montoli}},\
  and\ \bibinfo {author} {\bibfnamefont {P.}~\bibnamefont {Pizzochero}},\
  }\bibfield  {title} {\bibinfo {title} {Insights into the physics of neutron
  star interiors from pulsar glitches}\ }(\bibinfo {year} {2022})\ pp.\
  \bibinfo {pages} {219--281},\ \Eprint {https://arxiv.org/abs/2301.12769}
  {arXiv:2301.12769 [astro-ph, physics:nucl-th]} \BibitemShut {NoStop}%
\end{thebibliography}%

\end{document}